\pdfoutput=1
\documentclass[conf]{new-aiaa}
\usepackage{graphicx}
\usepackage{natbib}
\usepackage[table]{xcolor}
\usepackage{amsmath}
\usepackage{longtable,tabularx}
\usepackage{bm}
\usepackage{float}
\usepackage{subcaption}
\usepackage{array}
\newcolumntype{Y}{>{\centering\arraybackslash}X}

\title{Minimum-Fuel Spacecraft Trajectory Design Considering Control Allocation with a Constrained Pointing Profile}
\author{Dustin Sims\footnote{Graduate Student, AIAA Student Member.} and Artur Wolek\footnote{Assistant Professor, AIAA Senior Member.}
}
\affil{
Department of Mechanical Engineering and Engineering Science \\
University of North Carolina at Charlotte, Charlotte, North Carolina, 28223}
\begin{document}
\maketitle

\begin{abstract}
\looseness=-1
This paper considers the design of minimum-fuel spacecraft trajectories that maintain an inertial sensor boresight pointing direction while also considering the required actuator allocation for a given geometry of thrusters and reaction wheels. In traditional approaches to spacecraft trajectory design, the trajectory is sequentially refined by increasing the fidelity through an iterative process: first solving Lambert's problem with impulsive burns, then computing a finite-burn solution, and, lastly, allocating controls. At the control allocation stage, actuator commands such as thrust magnitudes, burn times, and reaction wheel torques are computed to achieve the finite-burn force time-history. However, when considering the orientation of the spacecraft and its thruster arrangement the actual amount of propellant consumed may be larger than predicted by the finite-burn solution. For example, the allocation may require  multiple thrusters to fire simultaneously to achieve a desired net thrust and the component of force from one thruster may cancel a component of force from another thruster, causing wasted fuel. In turn, this deviation in the expected spacecraft mass impacts how accurately the spacecraft reaches the desired terminal state if the finite-burn solution is followed exactly. Moreover, certain inertial thrust directions can only be achieved when the spacecraft is in particular orientations, leading to a thrust shortfall along portions of the trajectory where pointing constraints prohibit achieving the finite-burn reference thrust. This work presents two approaches for solving the trajectory optimization problem while addressing the above concerns. In the first approach, the sequential strategy described above is used; however, an orientation-aware outer loop iteratively refines the maximum thrust used by the finite burn solver until constraints are met. In the second approach, the control allocation and constraints are incorporated directly into the optimizer. The two approaches are demonstrated through illustrative examples of a Hohmann transfer with varying boresight pointing direction. The first approach trades fast computation times and small positional error by burning more propellant, whereas the second approach has longer computation times, no position error, and burns less propellant when warm started with the first approach.
\end{abstract}

\section{Nomenclature}

{\renewcommand\arraystretch{1.0}
 \noindent\begin{longtable*}{@{}l @{\quad=\quad} >{\raggedright\arraybackslash}p{0.65\linewidth}@{}} %
${\bm A},{\bm B}  $                    &thruster effectiveness matrix and reaction-wheel effectiveness matrix \\
 $\rm BCB$                             & burn-coast-burn sequence \\
 ${\bm c}^\mathcal{B}, \bm c$ & target vector in body and inertial frames, respectively \\
 $\rm DCM$                             & direction cosine matrix\\
 ${\bm d}$                             & target-S/C relative position unit vector \\
 $\hat{{\bm d}}_0,\hat{{\bm d}}_{\rm f}$     & direction of the initial and final velocity changes\\
 $\rm ECI$                             & Earth-centered inertial reference frame\\
 $E_{\rm rws}$ & reaction wheel effort\\
 ${\bm e}$                             & principal axis\\
 $\{G,{\bm b}_1,{\bm b}_2,{\bm b}_3\}$ & satellite-fixed body frame with unit vectors ${\bm b}_1,{\bm b}_2,$ and ${\bm b}_3 $, and origin point $G$\\
 $g$                                   & gravitational acceleration constant\\
 $\bm g, \bm g_{j,k}$ & spacecraft to target relative position vector and body-frame thrust direction \\
 ${\bm g}_r({\bm p}), {\bm g}_v({\bm p}) $ & proximity to target position and velocity functions\\
 $\mathcal{I},\mathcal{B}$             & inertial and body frames, respectively\\
 ${\bm I}_0, I_{\rm sp}$                           & initial and specific impulse\\
 ${\bm J} \in \mathbb{R}^{3 \times 3}$ & mass moment of inertia matrix\\
 $J({\bm u}(\cdot))$                   & composite cost functional \\
 $J_{\text{fb}}({\bm p})$              & cost function\\
 $\rm LVA$, $\rm ACS$              & large velocity adjuster and attitude control system\\
 ${\bm M}_{\text{net}}, \rm{rws}$  &  net torque and reaction wheels \\
 ${\bm m}$                             & vector of reaction wheel torques\\
 $m_0, m_{\rm f}, \dot{m}$         & initial, final mass, and mass flow rate\\
 $m_p,m_{p, {\rm onboard}}$ & mass of the propellant burned and onboard\\
 $N, M$                                & number of thrusters and reaction wheels\\
 $\{O,{\bm i}_1, {\bm i}_2,{\bm i}_3\}$& ECI reference frame with unit vectors ${\bm i}_1, {\bm i}_2$, and ${\bm i}_3$, and origin point $O$\\
 ${\bm p}, p_1, \dots  p_9$            & BCB vector and its components \\
 ${\bm p}_{\text{guess}},{\bm p}^*$    & guess and optimal parameter vector\\
 $\text{PWC}(t_0,t_{\rm f})$                 & piecewise continuous function on interval [$t_0,t_f$]\\
 $\bar{\bm q}, q_0,q_1,q_2,q_3,\tilde {\bm q}$ & quaternion vector, its components, and skew-symmetric matrix\\
 ${\bm R}_{\mathcal{A}}^{\mathcal{B}}$ & direction cosine matrix from frame $\mathcal{A}$ to another frame $\mathcal{B}$\\
 ${\bm r},x,y,z$                       & position vector and positional components\\
 $\bm r_{i/G}$ & $i$th thruster position relative to the center of mass\\
 $\dot{{\bm r}}, v_x,v_y,v_z$          & velocity vector and velocity components \\
 $\ddot{{\bm r}}$                      & acceleration vector\\
 $\rm S/C$                             & spacecraft\\
 ${\rm SF, WT}$ & shortfall and wasted thrust percents\\
 ${\bm s^\mathcal{B}}, \bm s$    & sensor boresight vector in the body and inertial frames, respectively \\
 $\mathcal{T}_i = \{P_i, \bm e_{1,i},\bm e_{2,i},\bm e_{3,i}\}$ & $i$th thruster reference frame with unit vectors $\bm e_{1,i}$, $\bm e_{2,i}$, $\bm e_{3,i}$ and origin point $P_i$\\
 ${\bm T}, T_i, {T_{{\rm max},i}} $      & thrust vector, $i$th thruster's thrust and maximum thrust\\
 $T_0, T_{\rm f}, \bm T^\mathcal{B}$& initial and final burns and thrust commanded in the body-frame\\
 $t, t_0,t_{\rm f}, t_{\rm f}^{\rm TOF}$                          & time, initial and final time, and time of flight \\
 ${\bm u}(t), \Omega, \Theta$          & control vector,  constraint set, admissible functions\\
 ${\rm W}_i = \{ W_i, {\bm p}_{1,i}, {\bm p}_{2,i}, {\bm p}_{3,i} \}$ & $i$th reaction wheel reference frame with unit vectors ${\bm p}_1,{\bm p}_2,$ and ${\bm p}_3 $, and origin point ${\rm W}_i$\\
 $w_T, w_M$                            & minimization of fuel consumption and reaction-wheel effort weights\\
 ${\bm x}_0, {\bm x}_{\rm f}$                & initial and terminal states\\
 $\bm \alpha$ & angular acceleration vector\\
 $\alpha_0, \alpha_f$                  & initial and terminal burn durations as fractions of the time-of-flight\\
 $\bm \beta, \beta_i$  & throttle vector and $i$th thruster's throttle \\
 $\Delta { \bm v}_0, \Delta {\bm v}_{\rm f}$ & change in initial and final velocity vectors\\
 $\theta_{\rm max}, {\bm h}({\bm x};{\bm c},{\bm s}^\mathcal{B})$ & maximum allowable pointing error, and pointing constraint function\\
 $\mu$                                 & gravitational parameter\\
 $\tau_{{\rm rws}, {\rm max}}, \bm \tau_{{\rm rws}, {\rm max}}$  & maximum reaction wheel torque scalar and vector\\
 ${\bm \tau}_{\rm thrusters} , {\bm \tau}_{\rm rws}, \bm \tau_{\rm pointing}$ & torques due to thrusters and reaction wheels, and feedforward pointing torque\\
 $\Phi$                                & principal angle\\
 $\bm \omega^{\mathcal{B}}_{\mathcal{I}}$  & angular velocity vector of the $\mathcal{B}$ frame relative to the $\mathcal{I}$ frame \\
  $||\cdot||, (\tilde{~\cdot~})$ & Euclidean norm and  map from  ${\bm q}$ to $\tilde {\bm q}$\\
  $\bm 1, \bm 1_{3\times3}$ & vector of ones and identity matrix\\
 $\cdot_0,\cdot_{\rm f},\cdot^{\text{Lam}}$  & initial and terminal subscripts and Lambert's problem superscript\\
 $\cdot_{\rm des}$, $\cdot_{\rm fb}$ & desired and finite-burn thruster subscripts\\
 \end{longtable*}}
 \setcounter{table}{0}

\section{Introduction}

\lettrine{S}{pacecraft} (S/C) orbit transfers are often achieved with a multi-step sequential design process \cite{wang2010control}.
First, Lambert's problem is solved for the initial and final velocities to transfer between two positions in a given time-of-flight~\cite{russell2019solution}. These velocities serve as initial guesses for the finite-burn problem, which determines the thrust vectors needed to achieve a trajectory satisfying the boundary conditions \cite{bai2023finite, scarritt2012finite}. Finally, the thrust vectors are converted into burn times for each thruster and organized into a burn table in a process known as thruster allocation \cite{scarritt2012finite, botelho2024explicit}. This table is uploaded to the S/C for use in orbit. This process can take significant time for each S/C, and lacks flexibility to changing environments, missions, and actuators (e.g., adapting to failed thrusters or reaction wheels).%

Automating the S/C trajectory design process to enable onboard computation has been a topic of recent interest, especially given recent advancements, such as NASA's High Performance Spaceflight Computing hardware  \cite{powell2018high}. Reference \cite{shirazi2018spacecraft} provides an in-depth review of the history of spacecraft trajectory optimization. The authors describe the early attempts at trajectory optimization which were analytical in nature \cite{marec2012optimal}. Engineers moved to numerical approaches such as the shooting method or dynamic programming. Orbit transfers are traditionally approximated with two impulses in a burn-coast-burn (BCB) design that simulates the first thruster burn away from the initial orbit, a coast time, and a secondary burn to match the destination orbit \cite{bai2023finite}. This is solved numerically using the nonlinear equations of motion for a spacecraft to minimize fuel usage or time \cite{bate2020fundamentals}. The authors in \cite{shirazi2018spacecraft} further describe more modern techniques with a comprehensive review of S/C trajectory optimization; they provide a taxonomy of approaches and how numerical methods solve the trajectory optimization problem. In \cite{panag2026thruster} the authors present a S/C with six degrees of freedom which can perform rendezvous and proximity operations near another S/C while preventing thruster plumes from affecting the target S/C. This is accomplished with an indirect method which integrates homotopy and continuation techniques (where the problem is simplified and smoothed) to solve the optimization problem. Furthermore, for low thrust applications, continuous thrust techniques have been developed for electric propulsion in \cite{gao2007near,sun2025relative}.

Considering thruster allocation and pointing constraints in S/C trajectory design has also been an area of research. Pointing constraints were traditionally implemented for Earth-facing S/C such as GPS satellites, and for observation S/C such as the Hubble and the James Webb telescopes where avoiding bright bodies (stars) is crucial for protecting sensitive equipment \cite{hablani1999attitude, spindler2002attitude}. Pointing constraints are often tied with attitude slew maneuvers where the goal is to minimize torques on the S/C \cite{junkins2012optimal, markley2014}. There are various thruster selection techniques which have been developed. Reference \cite{curti2010lyapunov} develops a Lyapunov control scheme which uses the error between the nonlinear dynamics and the reference linear model for thruster allocation. Wang and Xie developed a method to generate optimal thruster configurations for burn tables \cite{wang2009design}. Sato et al. demonstrated an optimal method to choose thruster locations for a S/C with $24$ candidate thruster locations where they have at least seven thrusters and a maximum of 24 thrusters \cite{sato2026optimal}.

Alongside advances in more classical optimization techniques, reinforcement learning (RL) has emerged as an alternative and promising approach for spacecraft trajectory design and execution. In \cite{sullivan2021multi} a multi-shooting method and multi-reward proximal policy optimization (MRPPO) are used to train an RL agent. This is computationally expensive and must be accomplished in the design phase due to the limited computational capabilities of spacecraft.
In \cite{ren2025RLself} the authors introduce particle swarm optimization (PSO) to a reinforcement learning framework. The approach allows for rapid training times and rapid trajectory planning (around $10$--$36$ seconds) for 500 test cases.
In \cite{oghim6714203adaptive} a continuous thrust rendezvous approach is developed by using a Lyapunov controller to guide the spacecraft to the target orbit and rendezvous with a S/C. In both \cite{ren2025RLself, oghim6714203adaptive} the objective is to minimize $\Delta v$.
However, neither source considers coupled attitude and translational dynamics of the S/C and control effort allocation.

In Table \ref{tab:comp of methods} we compare our approaches to those presented in the literature. The rows highlighted in gray are those closest to our approaches. In Table \ref{tab:comp of methods} the papers can be generalized as orbit transfer, rendezvous and proximity  operations (RPO), or convex constraint papers. References \cite{bai2023finite, ren2025RLself, chen2016optimality} are general orbit transfer techniques which leave out thruster allocation and pointing constraints. References \cite{panag2026thruster, oumer2022real, malyuta2020fast, zhang2020finite} are RPO papers that leave out orbit transfers (except for \cite{zhang2020finite}) but include thruster allocation and pointing constraints. References \cite{reynolds2020dual, polli2026analytical} present a method for powered descent and collision avoidance, respectively. Panag et al. \cite{panag2026thruster} is the closest to our work where a shooting method with thruster allocation and pointing constraints for the thrusters is studied in the context of RPO using the Clohessy-Wiltshire dynamics for modeling motion near a target S/C. Oumer and Kim \cite{oumer2022real} consider attitude and translation of CubeSats docking in the Hill frame where a decoupled thrust model is used. Zhang et al. \cite{zhang2020finite} match the structure of our orbit transfer the closest where a sequential approach with Lambert's problem as a guess is used, but they assume a single impulsive thruster, use particle swarm optimization, and constrain the thrust to be along the optimal thrust direction.

In this paper, we develop workflows which consider trajectory design including thruster and reaction wheel allocation where boresight pointing constraints are satisfied through an orbit transfer.
\begin{table}[h]
    \caption{Comparison of literature to our approaches where highlighted rows are closest to our approaches.}
    \label{tab:comp of methods}
    \renewcommand{\tabularxcolumn}[1]{m{#1}}
    \centering
    \scriptsize
    \setlength{\tabcolsep}{2pt}
    \setlength{\intextsep}{6pt plus 2pt minus 2pt}
    \renewcommand{\arraystretch}{1.1}
    \newcolumntype{Z}[1]{>{\hsize=#1\hsize\linewidth=\hsize\centering\arraybackslash}X}
    \begin{tabularx}{\textwidth}{Z{0.8}Z{1.5}Z{0.55}Z{0.8}Z{1.2}Z{1.3}Z{0.8}Z{0.9}Z{1.15}}
        \hline\hline
        Reference & Scenario/ Dynamics & Orbit Transfer & Objective & Solution Method & Thruster Model & Thruster Allocation/Layout & Reaction Wheel Model & Pointing Constraints\\ \hline
        Bai et al. \cite{bai2023finite} & orbit transfer - orbital elements with J2 perturbation & yes &min impulse (min fuel) & multistage sensitivity matrix; node sequence optimization& single finite thruster & no & no & no\\
        \rowcolor{gray!20} Panag et al. \cite{panag2026thruster} &  rendezvous - 6DOF Clohessy-Wiltshire dynamics and Euler's equations & no & min fuel & indirect single shooting method & finite continuous thrust model & yes & ideal control torque in lieu of RW model & thruster pointing constraints\\
        Ren et al. \cite{ren2025RLself} & N-impulse orbit transfer - nonlinear two-body Keplerian dynamics & yes & min fuel & self-evolutionary reinforcement learning & impulsive thrust model & no & no & no \\
        \rowcolor{gray!20} Oumer and Kim \cite{oumer2022real} & docking - Hill frame dynamics and Euler's equations & no & orbit - min energy; attitude - min fuel & sequential convex optimization (orbit) and analytical (attitude) & impulsive thrust model & yes & fully constrained & sensor boresight constraints\\
        Malyuta et al. \cite{malyuta2020fast} & docking - 6DOF double integrator (no central body) and Euler's equations & no & min thruster firing time & successive convexification & pulse impulsive thruster model & yes & no & docking port constraint cone and thruster plume keep out zones\\
        \rowcolor{gray!20} Zhang et al. \cite{zhang2020finite} & rendezvous - 6DOF two-body Keplerian dynamics; SO(3) attitude dynamics & yes & min $\Delta v$ & sequential: particle swarm optimization & single impulsive thruster model & no & ideal reaction wheels with torque limits & thruster points along optimal thrust vector\\
        Reynolds et al. \cite{reynolds2020dual}& powered descent - 6DOF dual quaternions; Newton-Euler equations & no & min fuel& successive convexification &single gimballed finite thruster model & no & no & sensor boresight constraints and approach cone\\
        Polli et al. \cite{polli2026analytical} & collision avoidance - linearized state transition matrix & no & min fuel & analytical & two models: impulsive thruster \& gimballed impulsive thruster & no & no & sensor boresight constraints\\
        Chen \cite{chen2016optimality} & orbit transfer - nonlinear two-body dynamics & yes & min fuel & Pontryagin extremals (bang-bang) & N-finite-burns; single thruster model & no & no & no \\%
        \rowcolor{gray!20}\textbf{Our approaches} & orbit transfer - 6DOF nonlinear two-body Keplerian dynamics; quaternions; Euler's equations & yes & min fuel & direct single shooting method (sequential and coupled) & MESSENGER spacecraft attitude thruster model & yes & ideal control torque with reaction wheel torque limits & sensor boresight constraints\\
        \hline\hline
    \end{tabularx}
\end{table}

\subsection{Contributions}
This work presents two approaches for solving a trajectory optimization and control allocation problem with pointing constraints. The first approach (Approach A) establishes a baseline using sequential refinement with a feedback loop to ensure the trajectory is flyable by the S/C and within torque limits, and the second (Approach B) integrates thruster allocation and torque limits into the optimizer directly (removing the  feedback loop). Thrust allocation is accomplished with a least-squares solver. Reaction wheel torque constraints are driven by the pointing constraints and are enforced directly through thrust allocation inside a feedback loop or optimizer depending on the approach. The optimizer iterations and wall clock time are recorded, and performance indicators are given for future comparisons.

The contributions of this paper are (1) a direct-shooting optimization formulation for S/C trajectory design that includes thruster and reaction-wheel allocation, saturation limits, and a zero pointing error constraint, (2) an orientation-aware method which adjusts the maximum thrust used for planning finite burns to account for orientation-dependent thrust capability, and (3) a comparison of two solution approaches on a Hohmann transfer with a realistic S/C model.

 Our approaches are limited to maneuvers for which reaction wheels do not exceed a maximum torque (we do not consider maximum angular momentum), so not all transfers are feasible with zero pointing error.   We also do not consider multi-revolution orbit transfers. Maintaining a zero pointing error is limiting, and in future work we will relax this constraint allowing a non-zero yet bounded pointing error.
\subsection{Organization}
The remainder of this paper is organized as follows. Section \ref{Problem form} describes the problem formulation. Section \ref{sec:methadology} presents the methodology of the approaches considered. Section \ref{sec:results} presents the results. Section \ref{sec:conclusion} concludes the paper.

\section{Problem Formulation} \label{Problem form}
This section describes the problem formulation by introducing the S/C translational dynamics, rotational dynamics, dynamics in state-space form, pointing constraints, cost function, and the formal problem statement.

\subsection{Spacecraft Translational Dynamics}
\begin{figure}[h!]
\centering
    \includegraphics[width=0.65\textwidth]{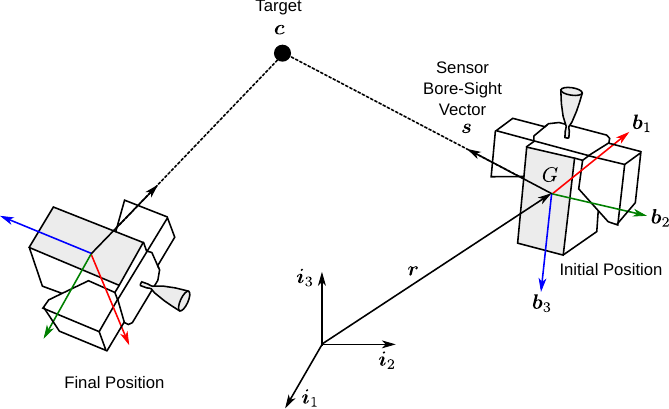}
    \caption{Sketch of problem formulation. A spacecraft with multiple thrusters and reaction wheels aims to travel from an initial position to a final position while satisfying a pointing error constraint to a fixed point in space.}
    \label{fig: concept}
\end{figure}

Let $\mathcal{I} = \{ O, {\bm i}_1, {\bm i}_2, {\bm i}_3 \}$ denote an Earth-centered inertial (ECI) reference frame with origin $O$ at the center of the Earth and orthonormal unit vectors where the ${\bm i}_1$ axis points in the vernal equinox direction, the ${\bm i}_3$ axis points at the celestial north pole, and ${\bm i}_2= {\bm i}_3 \times {\bm i}_1$ defined by the right-hand rule. Following \cite{vallado2013fundamentals}, the S/C is assumed to orbit the Earth subject to the classical two-body equations of motion:
\begin{equation}\label{eq:2body and T}
    \ddot{{\bm r}} = -\frac{\mu}{\Vert {\bm r}\rVert^3}{\bm r} + \frac{\bm T}{m} \;,
\end{equation}
where $\ddot{{\bm r}}$ is the acceleration vector, ${\bm r}$ is the position vector, $\mu$ is the gravitational parameter, $m$ is the S/C mass, and ${\bm T}$ is a thrust vector generated by the S/C. Unless otherwise stated, all vectors without superscripts are assumed to be resolved in the inertial frame. The thrust magnitude and direction are constrained by the magnitude and direction of individual thrusters onboard the S/C. Let $\mathcal{B} = \{ G, {\bm b}_1, {\bm b}_2, {\bm b}_3 \}$ denote a satellite-fixed body frame with origin $G$ at the center of mass (COM) of the S/C and with unit vectors ${\bm b}_1, {\bm b}_2$ and ${\bm b}_3$ pointing in orthogonal directions according to the right-hand rule. In Fig. \ref{fig: concept} we show a simplified sketch of our problem where the target is given by point $\bm c$ and sensor boresight is given by $\bm s$. The direction cosine matrix  ${\bm R}_{\mathcal{B}}^{\mathcal{I}}$ gives the orientation of the body frame relative to the inertial frame.
The S/C has $N$ thrusters and $M$ reaction wheels. Each thruster is assumed to fire in a single axis and is in a fixed body-relative orientation. The thrusters fire at point $P_i$ and this position relative to the center of mass is given by the relative position vector ${\bm r}_{i/G}$. Let $\mathcal{T}_i = \{ P_i, {\bm e}_{1,i}, {\bm e}_{2,i}, {\bm e}_{3,i} \}$ describe a reference frame centered on  $P_i$ with unit vectors ${\bm e}_{1,i}, {\bm e}_{2,i}, {\bm e}_{3,i}$ where ${\bm e}_{1,i}$ is the direction in which the $i$th thruster fires. The direction cosine matrix  ${\bm R}_{\mathcal{T}_i}^{\mathcal{B}}$ gives the orientation of the $i$th thruster frame relative to the body frame. Let $T_i$ denote the thrust produced by each thruster and suppose that this thrust is constrained as $0 \leq T_i \leq  T_{{\rm max},i}$, where $ T_{{\rm max},i}$ is the maximum thrust bound applied to each thruster $i$. The net thrust on the spacecraft in the ECI frame is:
\begin{align*}
    {\bm T} = {\bm R}_{\mathcal{B}}^{\mathcal{I}} \sum_{i=1}^N   {\bm R}_{\mathcal{T}_i}^{\mathcal{B}}  \begin{bmatrix} T_i  \\  0 \\ 0 \end{bmatrix} \;.
\end{align*}
The spacecraft has initial mass $m_0$, and final mass $m_{\rm f}$. The change in velocity $\Delta v$ is given by the rocket equation:
\begin{align}\label{eq: rocket}
    \Delta v &= v_e \ln\left(\frac{m_0}{m_{\rm f}}\right)\\
    &= I_{\rm sp}g \ln\left(\frac{m_0}{m_{\rm f}}\right)\;,
\end{align}
where $I_{\rm sp}$ is the specific impulse, and $g$ is the Earth's gravitational acceleration. Using the momentum thrust equation and the exit velocity equation \cite[Ch.~13]{curtis2019orbital}:
\begin{align*}
    T_i &= |\dot{m}_i|v_{e,i}, \quad i = 1,\ldots, N\\
    v_{e,i} & = I_{{\rm sp},i}g \;,
\end{align*}
and solving for the spacecraft's total mass flow-rate $\dot{m}$:
\begin{equation}
\label{eq: mdot}
    \dot m = \sum_{i=1}^N \dot m_i = - \frac{1}{ g} \sum_{i=1}^N \frac{T_i}{I_{{\rm sp},i}}, \qquad m(t_0) = m_0\;,
\end{equation}
where $\dot m_i$ is the mass flow rate of the $i$th thruster.
\subsection{Spacecraft Rotational Dynamics}\label{sec: sc dyn}
Euler's rotation theorem states that any rigid body can be brought from an arbitrary initial orientation to an arbitrary final orientation by a single rigid rotation through a principal angle $\Phi$ about the principal axis ${\bm e} = [e_1, e_2, e_3]^\top$. The quaternions (also known as Euler parameters) are defined in terms of this principal angle and principal axis as $q_0 = \cos (\Phi/2)$, $q_1 = e_1 \sin (\Phi/2), q_2 = e_2 \sin (\Phi/2),$ and $q_3 = e_3 \sin (\Phi/2)$ and are typically separated into the scalar part $q_0$ and the vector part ${\bm q} = [q_1,q_2,q_3]^\top$. Together the quaternion is denoted $\bar {\bm q} =[q_0,{\bm q}^\top]^\top$ and satisfies $\lVert \bar {\bm q} \rVert= 1$. In this work, we use quaternions to describe the S/C orientation (i.e., the body frame) relative to the inertial frame. The direction cosine matrix ${\bm R}_{\mathcal{I}}^{\mathcal{B}}(\bar{\bm q})$ can be computed from a quaternion as follows, and ${\bm R}_{\mathcal{B}}^{\mathcal{I}} = {({\bm R}_{\mathcal{I}}^{\mathcal{B}})}^\top$:
\begin{equation} \label{eq: R_qIB}
    {\bm R}_{\mathcal{I}}^{\mathcal{B}}(\bar {\bm q}) =
    \begin{bmatrix}
        q_0^2 + q_1^2 - q_2^2 - q_3^2 & 2(q_1 q_2 + q_0 q_3)       & 2(q_1 q_3 - q_0 q_2) \\
        2(q_1 q_2 - q_0 q_3)         & q_0^2 - q_1^2 + q_2^2 - q_3^2 & 2(q_2 q_3 + q_0 q_1) \\
        2(q_1 q_3 + q_0 q_2)         & 2(q_2 q_3 - q_0 q_1)       & q_0^2 - q_1^2 - q_2^2 + q_3^2
    \end{bmatrix}.
\end{equation}

Let ${\bm \omega}^\mathcal{B}_\mathcal{I}$ denote the instantaneous angular velocity vector of the $\mathcal{B}$ frame relative to the $\mathcal{I}$ frame.
The rotational kinematics are given by \cite[Ch. 3.5]{schaub2014analytical}:
\begin{align}
        \begin{bmatrix}
        \dot q_0 \\
        \dot {\bm q}
    \end{bmatrix} &= \frac{1}{2}
    \begin{bmatrix}
        - {\bm q}^\top \\
        q_0 {\bm 1}_{3 \times 3} + \tilde {\bm q}
    \end{bmatrix}
    {\bm \omega}^\mathcal{B}_\mathcal{I} \;,
    \label{eq: qdot}
\end{align}
where ${\bm 1}_{3 \times 3}$ is the identity matrix and the operator $\tilde{(~\cdot~)}$ maps $[{q_1,q_2,q_3}]^\top$ to the skew-symmetric matrix:
\begin{align*}
\tilde {\bm q} = \begin{bmatrix}
    0 & -q_3 & q_2 \\
    q_3 & 0 & -q_1 \\
    -q_2 & q_1 & 0
\end{bmatrix}\;.
\end{align*}
The rotational dynamics of the spacecraft are described by Euler's equations where the net moment ${\bm M}_{\rm  net}$ is:
\begin{align}
   {\bm M}_{\rm net} =  {\bm \tau}_{\rm thrusters} + {\bm \tau}_{\rm rws} &= {\bm J} \dot {\bm \omega}^\mathcal{B}_\mathcal{I} + {\bm \omega}^\mathcal{B}_\mathcal{I} \times ({\bm J} {\bm \omega}^\mathcal{B}_\mathcal{I}) \;.
   \label{eq:EulersEq}
\end{align}
The net moment consists of the angular acceleration and angular velocity vectors $\dot {\bm \omega}^\mathcal{B}_\mathcal{I}  = \bm \alpha^\mathcal{B}_\mathcal{I}$  and ${\bm \omega}^\mathcal{B}_\mathcal{I}$, respectively, ${\bm \tau}_{\rm thrusters}$ is the torque due to thrusters, and ${\bm \tau}_{\rm rws}$ is the torque due to reaction wheels (rws). The mass moment of inertia matrix expressed in the body frame is ${\bm J} \in \mathbb{R}^{3 \times 3}$. The thrusters generate a torque around the center of mass:
\begin{equation}
    {\bm \tau}_{\rm thrusters} = \sum_{i = 1}^N {\bm r}_{i/G} \times  {\bm R}_{\mathcal{T}_i}^{\mathcal{B}}  \begin{bmatrix} T_i  \\  0 \\ 0 \end{bmatrix} \;.
    \label{eq:torque_thrusters}
\end{equation}
Similar to how the thrusters are defined, the $M$ reaction wheels also have their own reference frames.  Let $\mathcal{W}_i = \{ W_i, {\bm p}_{1,i}, {\bm p}_{2,i}, {\bm p}_{3,i} \}$ describe a reference frame centered on the reaction wheel at point $W_i$ with unit vectors ${\bm p}_{1,i}, {\bm p}_{2,i}, {\bm p}_{3,i}$ where ${\bm p}_{3,i}$ is the spin axis of the $i$th reaction-wheel. The direction cosine matrix  ${\bm R}_{\mathcal{W}_i}^{\mathcal{B}}$ gives the orientation of the reaction-wheel relative to the body frame. The net torque applied by the reaction wheels is therefore:
\begin{align}
    {\bm \tau}_{\rm rws} = \sum_{i=1}^M {\bm R}_{\mathcal{W}_i}^{\mathcal{B}} \begin{bmatrix}
        0 \\ 0 \\ \tau_i
    \end{bmatrix} \;,
    \label{eq:torque_wheels}
\end{align}
where $\tau_i$ is the individual torque applied by each reaction wheel and is assumed ideal (i.e., the reaction wheels have no maximum angular momentum, can absorb angular momentum without becoming saturated, and produce a torque that is below a maximum torque $\tau_{{\rm rws}, {\rm max}}$). In this paper, a constant maximum torque $\tau_{{\rm rws}, {\rm max}}$ is assumed for all reaction wheels.
\subsection{State-Space Dynamics} \label{sec: ss dyn}
Let the  control vector (considering both thrusters and reaction wheels) be denoted ${\bm u} \in \mathbb{R}^{N+M}$ where:
\begin{equation*}
    {\bm u}(t) = [T_1(t), \ldots, T_N(t), \tau_1, \ldots, \tau_M]^\top \;.
\end{equation*}
The full state of the S/C can be described by the state vector ${\bm x} \in \mathbb{R}^7 \times \mathbb{S}^3 \times \mathbb{R}^4$ where $\mathbb{S}^3$ is the 3-sphere, i.e., $\mathbb{S}^3 = \{ \bar{\bm q} \in \mathbb{R}^4~:~ \lVert \bar{\bm q} \rVert = 1\}$ and the state components are ${\bm x} = [m, x, y, z, v_x, v_y, v_z, q_0, q_1, q_2, q_3, \omega_1, \omega_2, \omega_3, E_{\rm rws}]^\top$. In  state-space form, the dynamics  are:
\begin{align}
\dot {\bm x} &= {\bm f}({\bm x}, {\bm u}) \\
\begin{bmatrix}
\dot m  \\
    \dot {\bm r} \\
    \dot {{\bm v}} \\
        \dot q_0 \\
        \dot {\bm q} \\
    \dot  {{\bm \omega}}^\mathcal{B}_\mathcal{I} \\
    \dot{E}_{\rm rws}
\end{bmatrix}
&=
    \begin{bmatrix}
    - \frac{1}{ g} \sum_{i=1}^N \frac{T_i}{I_{{\rm sp},i}} \\
    {\bm v} \\
    -\frac{\mu}{\Vert {\bm r}\rVert^3}{\bm r} + \frac{\bm T}{m}\\
        - \frac{1}{2}{\bm q}^\top{\bm \omega}^\mathcal{B}_\mathcal{I} \\
        \frac{1}{2}(q_0 {\bm 1}_{3 \times 3} + \tilde {\bm q} ){\bm \omega}^\mathcal{B}_\mathcal{I} \\
        {\bm J}^{-1} [ ({\bm \tau}_{\rm thrusters} + {\bm \tau}_{\rm rws}) - {\bm \omega}^\mathcal{B}_\mathcal{I} \times ({\bm J} {\bm \omega}^\mathcal{B}_\mathcal{I}) ] \\
        \|\bm \tau _{\rm rws}\|_1
    \end{bmatrix}   \label{eq: ss expanded} \;,
\end{align}
where $E_{\rm rws}$ is the reaction wheel effort term used in the cost function and $\| \cdot \|_1$ is the 1-norm where we take the sum of the absolute value of the components. Let ${\rm PWC}(t_0, t_{\rm f})$ denote the set of real vector-valued piecewise continuous functions on the interval $[t_0, t_{\rm f}]$. At a given time $t \in [t_0,t_{\rm f}]$, the available input $ {\bm u}$ is confined to the control constraint set:
\begin{align*}
\Omega = \left(\bm \times^N_{i=1}  [0, \ T_{{\rm max},i}]\right)\times \left(\bm \times^M_{j=1}[-\tau_{\rm rws, {{\rm max}}}, \tau_{\rm rws, {{\rm max}}}]\right)\ \;,
\end{align*}
where the Cartesian product of multiple intervals is denoted with $\bm \times (\cdot)$.
The set of admissible, piecewise continuous control functions that satisfy the boundary conditions is:
\begin{align*}
\Theta = \{
{\bm u}(\cdot) \in {\rm PWC}(t_0, t_{\rm f}) : {\bm u} \in \Omega  \quad
\text{and $\bm u(\cdot)$ steers ${\bm x_0}$ to ${\bm x_{\rm f}}$ }
 \} \;,
\end{align*}
where
${\bm x}_0 = {\bm x}(t_0)$ is the initial condition at the initial time and ${\bm x}_{\rm f} = {\bm x}(t_{\rm f})$ is the terminal state at a terminal time $t_{\rm f} > t_0$. The initial time is assumed to be $t_0 = 0$.
\subsection{Pointing Constraints}
Let ${\bm s}^\mathcal{B}$ be a unit vector in the body frame describing the direction in which a directional sensor/antenna is aimed (i.e., the boresight direction). Let ${\bm c}$ be a vector in the inertial frame describing a target point of interest. The pointing constraint is to ensure that the sensor direction vector ${\bm s}^\mathcal{I} = {\bm R}^{\mathcal{I}}_{\mathcal{B}}(\bar {\bm q})\bm s ^\mathcal{B}$ remains closely aligned with the direction to the target point ${\bm c} - {\bm r}$ as the spacecraft translates and rotates. The unit vector describing the direction to the target point is:
\begin{equation}\label{eq: d}
{\bm d} = \frac{{\bm c} - {\bm r}}{\lVert {\bm c} - {\bm r} \rVert} \;.
\end{equation}
If $\theta_{\rm max}$ is the maximum allowable pointing error, then the pointing constraint can be written as:
\begin{equation}
    {\bm h}({\bm x}; {\bm c}, {\bm s}^\mathcal{B} ) =  {\bm R}_{\mathcal{B}}^{\mathcal{I}}(\bar {\bm q}){\bm s}^\mathcal{B} \cdot {\bm d} \geq \cos \theta_{\rm max} \;,
    \label{eq:thmax const}
\end{equation}
where $(\cdot)$ is the standard inner product. For this work we leave $\theta_{{\rm max}} = 0^\circ$ and will relax this assumption in future work.
\subsection{Cost Function}
We consider a composite cost functional that considers the total fuel expenditure from the thrusters and the control effort required by the reaction wheels of the S/C:
\begin{equation}
    J({\bm u}(\cdot) )= \int_0^{t_{\rm f}} \left( w_T \sum_{i=1}^N T_i (t)  +w_M\sum_{i=1}^M  |\tau_i(t)| \right)  \rm{d}t \;,
    \label{eq:cost}
\end{equation}
where $w_T$ is a scalar weight that prioritizes the objective to minimize fuel consumption and $w_M$ is a scalar weight that prioritizes minimizing reaction wheel torque. The weight $w_T$ is unit-less and the weight $w_M$ has units of $1/ {\rm m}$ so that \eqref{eq:cost} has units of $\rm N\cdot s$. In other words, the first term encourages the minimum fuel solution by minimizing the impulse and the second encourages minimizing the reaction wheel torque. For Approach A, $w_T = 1$ and $w_M  = 0$ due to handling thruster allocation after the finite-burn, and for Approach B we arbitrarily set $w_T = 1$ and $w_M = 0.5$ to prioritize fuel consumption, and leave weight tuning to future work. In \eqref{eq: ss expanded} we included $\dot{E}_{\rm rws}$ so that we do not need to integrate again the second term of \eqref{eq:cost} because ${E}_{\rm rws}(t) = \int^{t}_0\sum^M_{i=1}|\tau_i(\sigma)|{\rm d}\sigma$. Additionally, we add two constraints: The first to prevent the optimizer from accepting solutions which go through the central body (Earth in our examples) which we are orbiting with a minimum altitude $h_{\min}$ and the planet's radius $r_{\rm Earth}$:
\begin{align*}
    \|\bm r(t)\| \geq  r_{\rm Earth} + h_{\min}\;.
\end{align*}
The second constraint is for Approach B and the feedback loop of Approach A, the reaction wheel torque constraints:
\begin{align}
    | \tau_{i}| &\leq \tau_{\rm rws , {\rm max}} \quad i = 1,\ldots,M\;,
\end{align}
where we must rearrange for the format that the optimizer expects: $-\tau_{\rm rws , {\rm max}}\bm 1\leq \bm \tau_{\rm rws}\leq \tau_{\rm rws , {\rm max}}\bm 1$, written succinctly as:
\begin{align}
    \pm \frac{ \bm \tau_{\rm rws}}{\tau_{\rm rws , {\rm max}}}-{\bm{1}} &\leq 0 \label{eq: taurw}  \;,
\end{align}
where $\bm{1}$ is an $M\times1$ vector of ones.
\subsection{Problem Statement}
\label{sec:problem_statement}
The problem of the paper is then:
\begin{equation*}
\begin{aligned}
\min_{ {\bm u{(\cdot) }}} \quad & J(   {\bm u}(\cdot) ) \\
\text{such that} \quad & \dot {\bm x} = {\bm f}({\bm x}, {\bm u})\\
& {\bm u} \in \Theta\\
& {\bm x}(t_0) = {\bm x}_0\\
& {\bm x}(t_{\rm f}) = {\bm x}_{\rm f}\\
& {\bm h}({\bm x}; {\bm c}, {\bm s}^\mathcal{B} ) \geq \cos \theta_{\rm max}=1\\
&\|\bm r(t)\| \geq   r_{\rm Earth}+{h}_{\rm{min}}\\
& 0\leq  T_i \leq  T_{{\rm max},i} \quad i = 1,\ldots,N \\
& |\tau_{i}| \leq \tau_{\rm rws , {\rm max}} \quad i = 1,\ldots,M
\end{aligned}
\end{equation*}
where the initial and terminal conditions are ${\bm x_0}$ and ${\bm x_{\rm f}}$, respectively. The first seven rows of the dynamics from \eqref{eq: ss expanded} are used for Approach A and the full set are used for Approach B. The boundary conditions are:
\begin{align*}
    m(t_0) = m_0  &\qquad m(t_{\rm f}) = {\rm free} \\
    x(t_0) = x_0 &\qquad x(t_{\rm f})  = x_{\rm f}\\
    y(t_0) = y_0 &\qquad y(t_{\rm f}) =  y_{\rm f} \\
    z(t_0) = z_0 &\qquad z(t_{\rm f})  = z_{\rm f}\\
    v_x(t_0) = v_{x,0} &\qquad v_x(t_{\rm f})  = v_{x,\rm f} \\
    v_y(t_0) = v_{y,0} &\qquad v_y(t_{\rm f}) =  v_{y,\rm f}\\
    v_z(t_0) = v_{z,0} &\qquad v_z(t_{\rm f})  = v_{z,\rm f}\\
    q_0(t_0) = q_{0,0} &\qquad q_0(t_{\rm f})  = {\rm free}\\
    q_1(t_0) = q_{1,0} &\qquad q_1(t_{\rm f}) =  {\rm free} \\
    q_2(t_0) = q_{2,0} &\qquad q_2(t_{\rm f})  = {\rm free}\\
    q_3(t_0) = q_{3,0} &\qquad q_3(t_{\rm f})  = {\rm free}\\
    \omega_1(t_0) = \omega_{1,0} &\qquad \omega_1(t_{\rm f})  = {\rm free}\\
    \omega_2(t_0) = \omega_{2,0} &\qquad \omega_2(t_{\rm f})  = {\rm free}\\
    \omega_3(t_0) = \omega_{3,0}&\qquad \omega_3(t_{\rm f})  = {\rm free}\\
    E_{\rm rws}(t_0) = 0&\qquad E_{\rm rws}(t_{\rm f}) =   {\rm free}~\;.
\end{align*}
In summary, the problem is to find an optimal control ${\bm u}(\cdot)^* \in \Theta$ such that ${\bm u}(\cdot)^*$ steers ${\bm x_0}$ to ${\bm x_{\rm f}}$ with $t_{\rm f}> t_0$ and
$J({\bm u}(\cdot)^*) \leq J({\bm u}(\cdot))$ for all ${\bm u}(\cdot) \in \Theta$. We fix the final time to be equal to the time of flight (TOF) $t_{\rm f} = t^{\rm TOF}_{\rm f} = p_1+p_5+p_6$. For convenience, we refer to the initial position and velocity as ${\bm r}_0= [x_0, y_0, z_0]^\top$ and ${\bm v}_0 = [v_{x,0}, v_{y,0}, v_{z,0}]^\top$, respectively. Similarly, we refer to the
terminal position and terminal velocity as ${\bm r}_{\rm f}= [x_{\rm f}, y_{\rm f}, z_{\rm f}]^\top$ and ${\bm v}_{\rm f} = [v_{x,\rm f}, v_{y,\rm f}, v_{z,\rm f}]^\top$, respectively. Implicitly, the terminal mass is assumed to satisfy $m_{\rm f} > m_0 - m_{p, {\rm onboard}}$ where $m_{p, {\rm onboard}}$ is the mass of the propellant onboard the S/C.
\subsection{Assumptions}
\begin{figure}[h!]
    \centering
    \begin{minipage}[t]{0.48\linewidth}
        \centering
        \includegraphics[width=\linewidth]{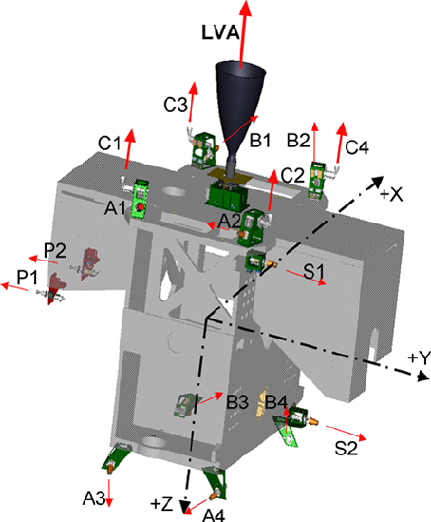}
        \caption{MESSENGER thruster layout \cite{McAdams}.}
        \label{fig:Messanger Thrust}
    \end{minipage}
    \hfill
    \begin{minipage}[t]{0.48\linewidth}
        \centering
        \includegraphics[width=\linewidth]{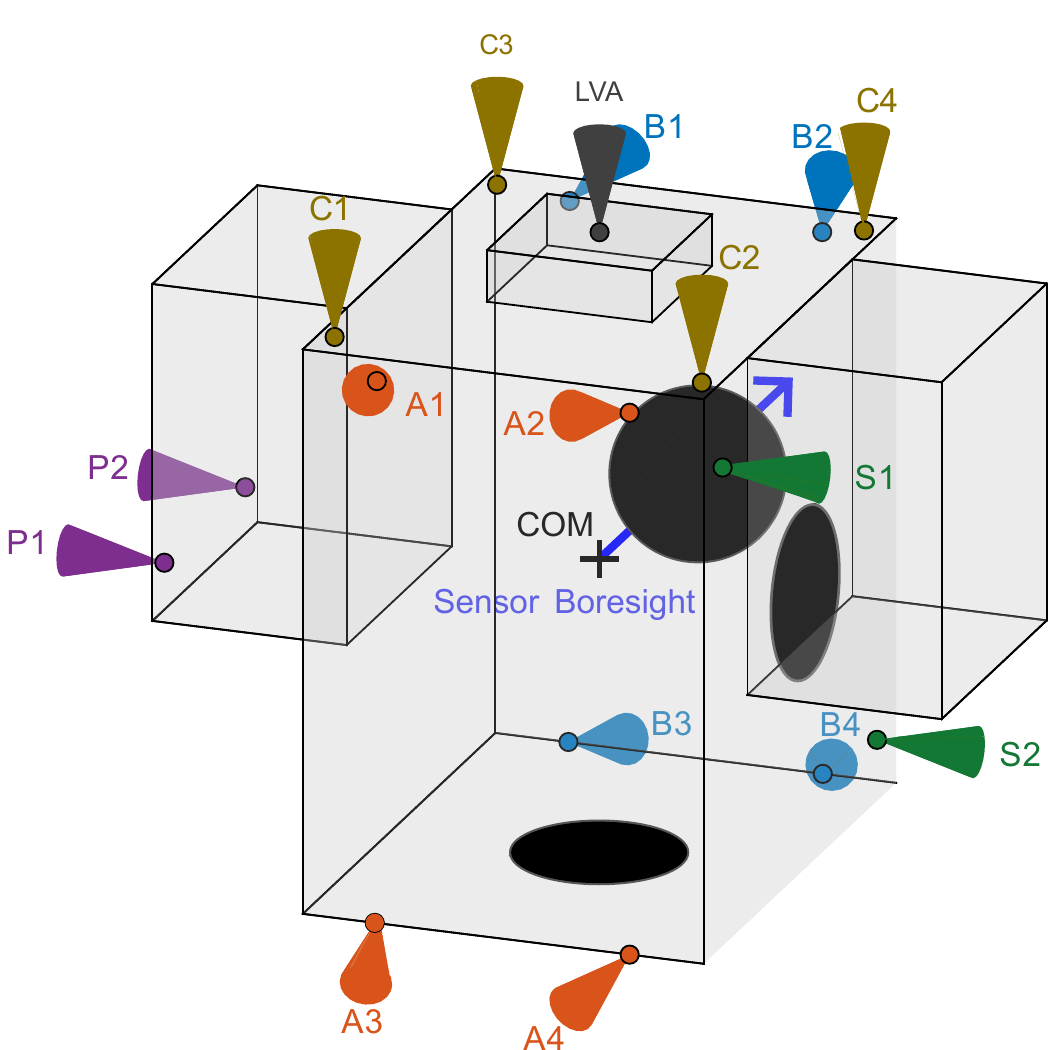}
        \caption{Simplified MESSENGER thruster layout.}
        \label{fig:thruster config}
    \end{minipage}
\end{figure}

Here we state shared assumptions for both approaches detailed in Section \ref{sec:methadology}.
\begin{enumerate}
    \item \emph{Dynamics:} Two-body dynamics are used throughout this formulation. The S/C is a rigid body with a fixed center of mass. The inertia $\bm{J}$ is held constant even as propellant is used.
    \item \emph{Propellant:} Mass is tracked through \eqref{eq: mdot}, and we assume there is sufficient propellant for every transfer.
    \item \emph{Thrusters:} We use a simplified MESSENGER S/C model with $N = 17$ body-fixed thrusters. Each thruster is assumed to be throttleable with no minimum impulse bit. The main thruster is labeled LVA (large velocity adjuster) which is capable of producing a maximum thrust of $667$ N. Additionally, there are four LVA steering thrusters labeled C1--C4 which can produce $22$ N of thrust each, and other thrusters to control attitude which each can produce $4.4$ N of thrust each as shown in Fig. \ref{fig:Messanger Thrust} and in \eqref{eq: T_max matrix}, respectively \cite{McAdams}. The sixteen thrusters (not including the LVA) are collectively referred to as the attitude control system (ACS) thrusters.
    \item \emph{Reaction Wheels:} There are three reaction wheels with one for each axis $M = 3$. They are assumed ideal with no momentum limits and have a maximum torque value of $\tau_{\rm rws, {{\rm max}}} = 0.0750$ $\rm N\cdot m$ as given in \cite{leary2007messenger}. We chose this as a modeling simplification instead of the four reaction wheels in a pyramid configuration that MESSENGER had \cite{McAdams}. The coupling from the stored reaction wheel momentum ($\bm \omega\times \bm h_{\rm rws}$) is neglected in Euler's equation.
    \item \emph{Initial Attitude:} The S/C is assumed to start with the boresight aligned with the target direction (pointed at Earth's center in our examples). The boresight vector is aligned with the body frame $\bm b_1$ axis. The initial angular velocity is defined by the initial tracking rate to keep the sensor boresight on the target and is given in Sec. \ref{sec: pointing app 1}. The initial roll is set by $\bm a_0 = [0,-1,0]$ and our initial rotation is given by $\bm R^{\mathcal{I}}_{\mathcal{B},0} = [\bm d,\bm d\times \bm a_0,\bm d\times(\bm d\times \bm a_0)]$ where $\bm d \perp \bm a_0$ holds at $t_0$. This initial roll is chosen to align the LVA thruster with the first Hohmann transfer burn.
\end{enumerate}
We chose the MESSENGER S/C due to its interesting and well-documented thruster layout. Additionally, the S/C's mission took it on planetary flybys of Earth and Venus on its way to its destination of Mercury which implies that the S/C has sufficient fuel for orbit transfers in Earth's orbit. In Table \ref{tab:params} we present the spacecraft parameters and use the values where possible as given by \cite{leary2007messenger,solomon2007messenger, Perry2015messengerMPD, McAdams, astronautix_mr106}. The mass flow rate was not given so we back calculate it using \eqref{eq: mdot}. In Table \ref{tab:thrusters} we present the thruster locations and directions as given by \cite{astronautix_mr106}. The inertia values used are from a posted data sheet  \cite{Perry2015messengerMPD}:
\begin{align*}
    \bm J &=
    \begin{bmatrix}
        408 & -0.11 & 0\\
        -0.11 & 406.2 & 4.54\\
        0 & 4.54 & 536.1
    \end{bmatrix} {\rm kg\cdot m^2}\;.
\end{align*}
The max thrust values are given by \cite{solomon2007messenger}:
\begin{align}
   \bm T_{{\rm max}} =
   [
     667,22,22,22,22,4.4, \dots,4.4
    ]^\top\rm ~N\;,
    \label{eq: T_max matrix}
\end{align}
where the first row corresponds to the LVA thruster, rows 2--5 correspond to the LVA steering thrusters, and rows 6--17 are twelve attitude control thrusters \cite{leary2007messenger}. We define the reaction wheel orientations with $\bm B$ where $\bm B$ is a $3\times 3$ identity matrix with each reaction wheel along the positive axes of $\boldsymbol b_1,\boldsymbol b_2,\boldsymbol b_3$.
\begin{table}[h]
    \caption{Spacecraft and actuator parameters.}
    \label{tab:params}
    \renewcommand{\tabularxcolumn}[1]{m{#1}}
    \centering
    \small
    \setlength{\tabcolsep}{2pt}
    \setlength{\intextsep}{6pt plus 2pt minus 2pt}
    \renewcommand{\arraystretch}{1.1}
    \begin{tabularx}{\textwidth}{p{2in}Yp{3.5in}}
        \hline\hline
        \textbf{Parameter} & \textbf{Symbol} & \textbf{Value} \\ \hline
        Initial mass & $m_0$ & 1107 kg \cite{solomon2007messenger} \\
        Specific impulse & $I_{\mathrm{sp}}$  & (LVA, C1-C4, attitude thrusters) 316 \cite{leary2007messenger}, 235 \cite{astronautix_mr106}, 220 s \cite{leary2007messenger}  \\
        Max thrust per thruster & $T_{{\rm max},i}$ &(LVA, C1-C4, attitude thrusters) 667, 22, 4.4 N \cite{solomon2007messenger} \\
         Maximum reaction wheel torque & $\bm \tau_{\rm rws,{\rm max}}$& $0.0750$ $\rm N\cdot m$\\
        Minimum altitude & ${h}_{\min}$ & 200 km \\
        Mass flow rate & $\dot{m}$ & (LVA, C1-C4, attitude thrusters) 0.215, 0.0095, 0.0020 kg/s \\
        Gravitational parameter & $\mu$ & $3.986004415\times10^{14}$ $\rm m^3/s^2$\\
        Earth's gravitational acceleration & $g$ & $9.81$ $\rm m/s^2$\\
        Earth's radius &$r_{\rm Earth}$&$6378.136$ km\\\hline\hline
    \end{tabularx}
\end{table}

\begin{table}[h!]
    \caption{Thruster layout \cite{astronautix_mr106} where the thruster number is indexed with $i$, the position from the center of mass (COM) $\bm r_{i/G}$ is measured in meters, and the thrust direction $\bm T_{{\rm dir},i}$ is a unit vector.}
    \label{tab:thrusters}
    \renewcommand{\tabularxcolumn}[1]{m{#1}}
    \centering
    \small
    \setlength{\tabcolsep}{2pt}
    \setlength{\intextsep}{6pt plus 2pt minus 2pt}
    \renewcommand{\arraystretch}{1.1}
    \newcolumntype{Z}[1]{>{\hsize=#1\hsize\linewidth=\hsize\centering\arraybackslash}X}
    \begin{tabularx}{\textwidth}{Z{0.6}Z{0.6}Z{1.4}Z{1.4}}
        \hline\hline
        \textbf{Thruster Number $i$} & \textbf{Thruster} & \textbf{Position from COM} $\bm r_{{i/G}}$ (m) & \textbf{Thrust Direction} $\bm T_{{\rm dir},i}$ \\ \hline
        1  & LVA & $( 0,\       0,\      -0.7920)$ & $(0,\ 0,\ 1)$ \\
        2  & C1  & $(-0.5406,\ -0.4457,\ -0.6674)$ & $(0,\ 0,\ 1)$ \\
        3  & C2  & $(-0.5395,\  0.4445,\ -0.6672)$ & $(0,\ 0,\ 1)$ \\
        4  & C3  & $( 0.5404,\ -0.4451,\ -0.6670)$ & $(0,\ 0,\ 1)$ \\
        5  & C4  & $( 0.5396,\  0.4449,\ -0.6671)$ & $(0,\ 0,\ 1)$ \\
        6  & A1  & $(-0.6412,\ -0.3068,\ -0.6121)$ & $(0.9328,\ -0.2505,\  0.2591)$ \\
        7  & A2  & $(-0.6422,\  0.3067,\ -0.6121)$ & $(0.9328,\  0.2505,\  0.2591)$ \\
        8  & A3  & $(-0.6425,\ -0.3113,\  0.7019)$ & $(0.9331,\ -0.2506,\ -0.2579)$ \\
        9  & A4  & $(-0.6431,\  0.3071,\  0.7018)$ & $(0.9331,\  0.2506,\ -0.2579)$ \\
        10 & B1  & $( 0.6411,\ -0.3056,\ -0.6105)$ & $(-0.9328,\ -0.2505,\  0.2591)$ \\
        11 & B2  & $( 0.6403,\  0.3069,\ -0.6115)$ & $(-0.9328,\  0.2505,\  0.2591)$ \\
        12 & B3  & $( 0.6404,\ -0.3086,\  0.7017)$ & $(-0.9331,\ -0.2506,\ -0.2579)$ \\
        13 & B4  & $( 0.6403,\  0.3084,\  0.7021)$ & $(-0.9331,\  0.2506,\ -0.2579)$ \\
        14 & S1  & $(-0.5136,\  0.4858,\ -0.4629)$ & $(0,\ -1,\ 0)$ \\
        15 & S2  & $( 0.5114,\  0.4867,\  0.5533)$ & $(0,\ -1,\ 0)$ \\
        16 & P1  & $(-0.2685,\ -0.9577,\  0.0369)$ & $(0,\  1,\ 0)$ \\
        17 & P2  & $( 0.2692,\ -0.9571,\  0.0376)$ & $(0,\  1,\ 0)$ \\ \hline\hline
    \end{tabularx}
\end{table}

\section{Methodology}
\label{sec:methadology}
\begin{figure}[h!]
    \centering
    \includegraphics[width=0.75\linewidth]{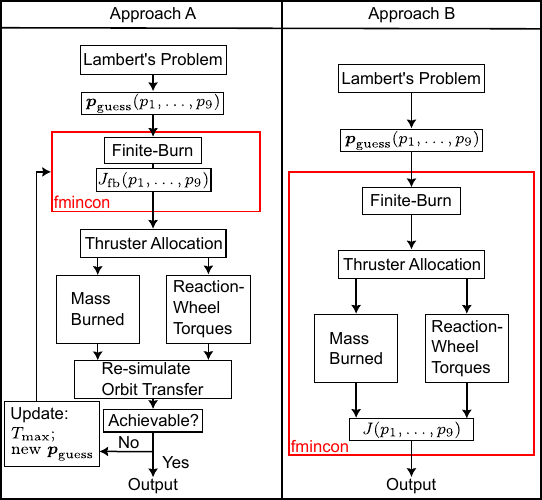}
    \caption{Flow chart of our approaches: On the left is Approach A where the finite-burn is the only step optimized. On the right thruster allocation and reaction wheel torque constraints are integrated into the optimizer.}
    \label{fig:Flow Chart}
\end{figure}

This section discusses two approaches based on a sequential refinement formulation that solves the above problem. In the first approach, we solve the trajectory optimization problem following the traditional sequence of Lambert's problem followed by a finite-burn solved using an optimizer, generating a pointing reference, attitude control, and control allocation. However, we add an outer feedback loop where we re-simulate the orbit transfer and ensure that the optimized thrust vector and burn times are feasible for the spacecraft. In the second approach, we integrate the  control allocation into the optimizer to enforce torque constraints. In Fig. \ref{fig:Flow Chart} we show the flow of our two approaches.

\subsection{Approach A: Sequential Refinement with Constrained Orientation (An Uncoupled Direct Shooting Method)} \label{Sec: Approach A}
In this approach we use the first seven rows of \eqref{eq: ss expanded}; ignoring the rotational dynamics and the reaction wheel effort. The approach is summarized as follows:
\begin{enumerate}
    \item \emph{Time of flight (TOF):} Compute the time-of-flight by solving Lagrange's equation for the minimum energy ellipse to obtain the time of flight $t_{\rm f}^{\rm TOF}$ as given by Ref. \cite[Sec.~7.6]{vallado2013fundamentals} and simplified to $t_{\rm f}^{\rm TOF} = \sqrt{a^3/\mu}\left(\pi\mp(\beta_e - \sin(\beta_e))\right)$ where $a$ is the semi-major axis and $\beta_e$ is a Lagrange angle. The angle $\beta_e$ is given by $\sin(\beta_e/2) = \sqrt{\left(\|\bm r_0\|+\|\bm r_{\rm f}\|-c\right)/4a}$ where $ c = \sqrt{\|\bm r_0\|^2+\|\bm r_{\rm f}\|^2-2\|\bm r_0\|\|\bm r_{\rm f}\|\cos(\Delta \theta)}$, $a = (\|\bm r_0\|+\|\bm r_{\rm f}\|+c)/4$, and $\cos(\Delta\theta) =(\bm r_0\cdot\bm r_{\rm f})/(\|\bm r_0\|\|\bm r_{\rm f}\|)$. We simplify the time of flight equation from Vallado \cite{vallado2013fundamentals} by setting the original equation to have no full revolutions $n_{\rm rev}=0$, for the minimum energy ellipse so $\alpha_e = \pi$ (the other Lagrange angle), and we pick the short way around unless that would cause the transfer to be in the opposite direction of the first orbit \cite{vallado2013fundamentals}, in which case we choose the long way around (i.e., plus instead of minus inside the $t_{\rm f}^{\rm TOF}$ equation).
    \item \emph{Impulsive maneuver approximation:} Solve Lambert's problem using the initial and final position vectors, ${\bm r}_0 =[x_0, y_0, z_0]^\top$ and ${\bm r}_{\rm f} =[x_{\rm f}, y_{\rm f}, z_{\rm f}]^\top$, respectively, to obtain the initial and final velocity, ${\bm v}_0^{\rm Lam}$ and ${\bm v}^{\rm Lam}_{\rm f}$.
    \item \emph{Finite-burn approximation:} Use Lambert's problem solution to guide the initial guess of a finite-dimensional optimization that parametrizes the trajectory as a burn-coast-burn sequence. The burns are modeled as constant thrust burns (with fixed direction in the inertial frame).
    \item \emph{Pointing reference:} Along the optimized trajectory, compute the target direction $\bm d(t)$ and its derivatives $\dot{{\bm{d}}}$ and $\ddot{\bm{d}}$ to produce the desired angular velocity and acceleration of the boresight vector. Assume that the S/C begins with the boresight aligned with the target direction.
    \item \emph{Control allocation:} At each instant of a burn, rotate the inertial thrust into the body-frame and allocate thrusters to produce the required net thrust. Then compute the resulting thruster torque.
    \item \emph{Attitude control:} Track the pointing reference with a feedforward net torque during the transfer. We use \texttt{ode45} to integrate for the quaternion and angular velocity.
    \item \emph{Reaction-wheel torques:} The reaction wheels supply the difference between the required attitude torque (from step 6) and the thruster torque (from step 5) using the pseudo-inverse.
    \item \emph{Re-simulate with constraints:} After control allocation the trajectory flown can miss due to mass changes and a ``shortfall'' in the thrust vector where the commanded thrust is greater than what can be provided in the commanded direction, so we must re-simulate  with the real thrust values. If the largest shortfall is within the tolerance then we say the S/C reached the final orbit within some positional error. If not, then we adjust the thrust bound to a lower value by sampling the produced thrust over each burn. We compare the sampled thrust values to the commanded thrust in the body frame where we use the bisection method to find the maximum produced thrust magnitude for each sample. We compare this with the other samples and keep the minimum thrust magnitude. Then we update our maximum thrust  and repeat until the largest shortfall is within tolerance.
\end{enumerate}
The above procedure allows computation of the first term from the cost function \eqref{eq:cost} where we follow the traditional sequential approach optimizing just the finite-burn. We calculate the time of flight by finding the minimum energy ellipse and then using Lagrange's time equation for the time of flight. Lambert's problem is a classical problem in orbital mechanics and there exist many solvers. Our implementation uses the method in Ref. \cite{thompson2018complete}. The method is based upon Battin's method with provisions for the singularity at $180$ degrees, multi-revolution solutions, and resolution of the direction of motion that Lambert's problem solution approaches struggle with. Additionally, for coplanar circular orbits a $180$ degree transfer Lambert's problem is equivalent to the Hohmann transfer solution for the minimum energy ellipse and we use the Hohmann solution in this case. The finite-burn approximation models the trajectory using a nine-dimensional parameter vector ${\bm p} = [p_1, \ldots, p_9]^\top$. Parameters $p_1$, $p_5$, and $p_6$ represent the duration of the initial burn, coast, and final burn, respectively. During the first burn the thrust vector is assumed to be a constant in the inertial frame, ${\bm T}_{0} = [p_2, p_3, p_4]^\top$. Similarly, during the final burn the thrust vector is ${\bm T}_{\rm f} = [p_7, p_8, p_9]^\top$. To determine the final position of the spacecraft we solve the initial  value problem of \eqref{eq: ss expanded} where we only consider rows 1 through 7 (i.e., no attitude terms or the reaction wheel term), with initial position ${\bm r}_0$ and initial velocity ${\bm v}_0$ at initial time $t_0 = 0$ using the control history and defining $\bm 0$ as a $3\times1$ zero vector:
\begin{align*}
    {\bm T} &=
    \begin{cases}
        {\bm T}_{0} & 0 \leq t < p_1 \\
        {\bm 0} & p_1 \leq t < p_1 + p_5 \\
        {\bm T}_{\rm f} & p_1 + p_5 \leq t < p_1 + p_5 + p_6
    \end{cases} \;.
\end{align*}

The initial value problem is simulated numerically using an Adams-Bashforth-Moulton solver, orders 1--13, integration routine (implemented as \texttt{ode113} in MATLAB) to determine the final position ${\bm r}_{\rm simulated}(t_{\rm f})$ and final velocity ${\bm v}_{\rm simulated}(t_{\rm f})$ at the final time $t_{\rm f} = p_1 + p_5 + p_6$. We use \texttt{fmincon} (in MATLAB) as the optimizer in this work and use the sequential quadratic programming (SQP) algorithm. We chose \texttt{ode113} due to the nested nature of the BCB sequence within \texttt{fmincon} where the gradients of the constraint are noisy due to the solver calculating them, and to allow for tight tolerances in the ODE. The ODE solver \texttt{ode113} uses a multi-step process and adjusts the order of the solver adaptively allowing for larger step sizes at tight tolerances as recommended by the MATLAB documentation in \cite{mathworks_odesolver}.  The proximity of the resulting integration to the target position and velocity is encapsulated by the functions:
\begin{align*}
    {\bm g}_r({\bm p}) &=  \frac{{\bm r}_{\rm simulated}(t_{\rm f}) - {\bm r}_{\rm f}}{\|\bm r_{\rm f}\|} \\
    {\bm g}_v({\bm p}) &=  \frac{{\bm v}_{\rm simulated}(t_{\rm f}) - {\bm v}_{\rm f}}{\|\bm v_{\rm f}\|}     \;,
\end{align*}
which serve as constraints for the subsequent optimization and are normalized for numerical conditioning. The cost function approximates the first term of \eqref{eq:cost} as:
\begin{align}
    J_{\text{fb}}({\bm p}) &= p_1 \lVert {\bm T}_{0}\rVert  + p_6
    \lVert {\bm T}_{\rm f}\rVert
 \\
    &=  {p_1} \sqrt{p_2^2 + p_3^2 + p_4^2} +   p_6  \sqrt{p_7^2 + p_8^2 + p_9^2} \;,
    \label{eq: Jfb -App A}
\end{align}
which is equivalent to the total impulse applied during two burns. During this stage thrust is treated as if produced by a single ideal thruster aligned with the thrust direction and the mass flow in \eqref{eq: mdot} reduces to $\dot{{m}} = -\|\bm T\|/(I_{\rm sp}g)$. Thus, the propellant consumed is:
\begin{align}
    {m}_{\rm{fb}} = \frac{J_{\rm fb}(\bm p)}{I_{{\rm sp}}g}\;,
    \label{eq: mass_ideal}
\end{align}
where we underestimate the mass used by using the highest $I_{\rm sp}$ value from Table \ref{tab:params}.
The finite-burn optimization is:
\begin{equation*}
\begin{aligned}
\min_{ {\bm p }} \quad & J_{\text{fb}}({\bm p}) \\
\text{such that} \quad & {\bm g}_r({\bm p}) = 0 \\
& {\bm g}_v({\bm p}) = 0 \\
& p_1,p_5,p_6\geq 1\\
& p_1+p_5+p_6 =t_{\rm f}\\
& | p_i| \leq T_{\rm max}, \quad i = 2,3,4 \quad {\rm and} \quad i = 7,8,9\\
& \| \bm T_{\rm burn}\| \leq T_{\rm max}, \quad {\rm burn} \in \{0, {\rm f\}}\\
& \|\bm r(t)\|\geq  r_{\rm Earth} + {h}_{\min}
\end{aligned} \;,
\end{equation*}
which is equivalent to minimizing propellant for an ideal thruster. The sixth and seventh row (starting at $ J_{\rm fb}(\bm p)$) from the minimization are the solver bounds and a constraint equation respectively where the first bounds the search region for the optimizer and the second constrains the magnitude of the thrust vector. The last term constrains the S/C above a minimum altitude. The gradient of the cost function for the first approach is defined as:
\begin{equation}\label{eq: Impulse Gradients}
    \nabla J_{\text{fb}}({\bm p})
    =
    \begin{bmatrix}
        \frac{\partial J_{\text{fb}}({\bm p})}{\partial p_1} &
        \frac{\partial J_{\text{fb}}({\bm p})}{\partial p_2} &
           \hdots  &
        \frac{\partial J_{\text{fb}}({\bm p})}{\partial p_9}
    \end{bmatrix}^\top
\end{equation}
can be supplied to the solver to improve computational efficiency,
where:
\begin{equation}\label{eq: Expanded gradients}
\begin{array}{c c c}
        \frac{\partial J_{\rm fb}}{\partial p_1} = \sqrt{p_2^2+p_3^2+p_4^2} & \frac{\partial J_{\text{fb}}}{\partial p_2} = \frac{p_1p_2}{\sqrt{p_2^2+p_3^2+p_4^2}} & \frac{\partial J_{\text{fb}}}{\partial p_3} = \frac{p_1p_3}{\sqrt{p_2^2+p_3^2+p_4^2}}  \\

       \frac{\partial J_{\text{fb}}}{\partial p_4} = \frac{p_1 p_4}{\sqrt{p_2^2+p_3^2+p_4^2}}&
    \frac{\partial J_{\text{fb}}}{\partial p_5} = 0&  \frac{\partial J_{\text{fb}}}{\partial p_6} = \sqrt{p_7^2+p_8^2+p_9^2}\\
        \frac{\partial J_{\text{fb}}}{\partial p_7} = \frac{p_6p_7}{\sqrt{p_7^2+p_8^2+p_9^2}} & \frac{\partial J_{\text{fb}}}{\partial p_8} = \frac{p_6p_8}{\sqrt{p_7^2+p_8^2+p_9^2}}&
           \frac{\partial J_{\text{fb}}}{\partial p_9} = \frac{p_6p_9}{\sqrt{p_7^2+p_8^2+p_9^2}}
\end{array} \;.
\end{equation}
The gradients of the constraint function $\nabla  {\bm g}_r$ and $\nabla  {\bm g}_v$, and the cost function of Approach B are not straightforward to derive and are thus computed by the solver using central finite differencing. In Approach A we use forward finite differencing because the cost gradient is analytic and we just need the constraint function gradients. The optimization problem requires an initial guess, which is facilitated by the solution of Lambert's problem computed during the previous step. From Lambert's problem we can compute the total change in velocity for the initial and final burns:
\begin{align*}
    \Delta {\bm v}_{0} = {\bm v}(t_0)^{\rm Lam} -  {\bm v}_0 \\
    \Delta {\bm v}_{\rm f} = {\bm v}_{\rm f} - {\bm v}(t_{\rm f})^{\rm Lam} \;.
\end{align*}
For initial guess construction we assume a constant mass and constant thrust vector where the corresponding impulse over the initial burn period is:
\begin{align}
    {\bm I}_{0} = \int_0^{\Delta t_{0}} {\bm T}_{0}{\rm d}t \label{eq: impulse}
    &= m_0 \Delta {\bm v}_{0}  \\ {\bm T}_{0} t_{\rm f}^{\rm TOF} \alpha_{0}  &=  m_0 \Delta {\bm v}_{0} \;,
\end{align}
where the burn duration is expressed as a fraction of the total time-of-flight computed from Lambert's problem, i.e., $\Delta t_0 = \alpha_{0}t_{\rm f}^{\rm TOF}$. Now construct a unit vector in the direction of the initial and final velocity changes, $\hat {\bm d}_{0} = \Delta {\bm v}_{0} / \lVert \Delta  {\bm v}_{\rm 0} \rVert$ and $\hat {\bm d}_{\rm f} = \Delta {\bm v}_{\rm f} / \lVert \Delta  {\bm v}_{\rm f} \rVert$, respectively. Assuming maximum thrust, select ${\bm T}_{0} = T_{\rm max} \hat {\bm d}_{0} $, where $T_{\rm max}$ is a thrust bound that can be satisfied by appropriate actuation of individual thruster combinations. Based on this analysis:
\begin{align}
    \alpha_{0}  =  \frac{m_0 \lVert   {\bm v}(t_0)^{\rm Lam} -  {\bm v}_0 \rVert  }{t_{\rm f}^{\rm TOF} T_{\rm max} } \qquad \text{and} \qquad
    {\bm T}_{ 0,{\rm guess}} = T_{\rm max} \hat {\bm d}_{0}  \label{eq: alpha0} \;.
\end{align}
A similar calculation gives the parameter $\alpha_{\rm f}$ describing the fraction of time-of-flight allocated to the final burn:
\begin{align}
    \alpha_{\rm f}  =  \frac{m_2 \lVert   {\bm v}_{\rm f} - {\bm v}(t_{\rm f})^{\rm Lam} \rVert}{t_{\rm f}^{\rm TOF} T_{\rm max} } \qquad \text{and} \qquad
    {\bm T}_{\rm f, guess} = T_{\rm max} \hat {\bm d}_{\rm f}  \label{eq: alphaf}\;,
\end{align}
where $m_2$ is the mass remaining after the initial burn. An initial guess can then be selected as:
\begin{equation}
    \label{eq: p_guess Approach A}
    {\bm p}_{\rm guess} = [\alpha_{0}t_{\rm f}^{\rm TOF},~ {\bm T}_{\rm 0, guess}^\top,~ (1-\alpha_{0} - \alpha_{\rm f})t_{\rm f}^{\rm TOF},~\alpha_{\rm f}t_{\rm f}^{\rm TOF},~ {\bm T}_{\rm f,guess}^\top ]^\top \;.
\end{equation}
Once the solver returns an optimal parameter vector ${\bm p}^*$ we proceed to compute the control allocation and required reaction wheel torques. We illustrate the control allocation procedure for a generic thrust ${\bm T}$ and the approach can then be applied using both ${\bm T}_{0}$ and ${\bm T}_{\rm f}$. Let $\beta_i \in [0,1]$ denote the amount of thrust each individual thruster applies (i.e., $T_i = \beta_i T_{{\rm max},i}$). The net thrust vector is then:
\begin{equation}
    {\bm T} = \begin{bmatrix}
        T_x \\
        T_y \\
        T_z
    \end{bmatrix}=  {\bm R}_{\mathcal{B}}^{\mathcal{I}} \sum_{i=1}^N   {\bm R}_{\mathcal{T}_i}^{\mathcal{B}}  \begin{bmatrix} \beta_i  \\  0 \\ 0 \end{bmatrix}  T_{{\rm max},i}\;.
    \label{eq: T_vec}
\end{equation}
The desired thrust vector in the body frame is ${\bm T}^{\mathcal{B}} = {\bm R}_{\mathcal{I}}^{\mathcal{B}} (\bar {\bm q}) {\bm T}$ where ${\bm R}_{\mathcal{I}}^{\mathcal{B}} (\bar {\bm q})  = [{\bm R}_{\mathcal{B}}^{\mathcal{I}} (\bar {\bm q}) ]^\top$.
The orientation $\bar {\bm q}$ follows the pointing law described in Sec. \ref{sec: pointing app 1},  so ${\bm T}^{\mathcal{B}}(t)$ must be recalculated at every step of a burn as the attitude changes. We omit the $(t)$ time dependence portion of the equation and it is assumed that the time-varying values are clear from inspection.
In general, for a large number of thrusters there may not be a unique solution to the above constraint. Further, let ${\bm \beta} = [\beta_1, \ldots, \beta_N]$ represent the fraction of each thruster's throttle, i.e., $0\leq\beta_i\leq 1$ for all $i=1,\ldots,N$ and at a given instant thruster $i$ produces the thrust $\beta_i T_{{{\rm max}},i}$. The total thrust in the body frame can then be expressed as:
\begin{align}
    {\bm T}^{\mathcal{B}}& = \sum_{i=1}^N   {\bm R}_{\mathcal{T}_i}^{\mathcal{B}}  \begin{bmatrix} \beta_i  \\  0 \\ 0 \end{bmatrix}T_{{\rm max},i} =  {\bm A} \bm M {\bm \beta}\label{eq: T_B}
\end{align}
where:
\begin{align}
    {\bm M}& = {\rm diag}([T_{{\rm max,}1}, \ldots, T_{{\rm max},N}])
\end{align}
and where:
\begin{align}
    {\bm A} =
    \begin{bmatrix}
         {\bm R}_{\mathcal{T}_1}^{\mathcal{B}} {\bm d}_1 &
         \cdots &
         {\bm R}_{\mathcal{T}_N}^{\mathcal{B}} {\bm d}_1
    \end{bmatrix}
    \in \mathbb{R}^{3 \times N}
    \label{eq: A}
\end{align}
is a thruster effectiveness matrix and ${\bm d}_1 = [1, 0, 0]^\top$.
This leads to a subproblem:
\begin{equation}
\begin{aligned}
\min_{ {\bm \beta} } \quad & \frac{1}{2}
\lVert {\bm A}\bm M{\bm \beta} -  {\bm T^{\mathcal{B}}}\rVert^2+ \frac{1}{2}\lambda \lVert\bm \beta\rVert^2
\\
\text{such that} \quad & 0 \leq \beta_1 \leq 1 \\
& \qquad \vdots \\
& 0 \leq \beta_N \leq 1 \\
\end{aligned} \;,
\label{eq: beta Approach A}
\end{equation}
where $\lambda = \kappa{\rm max}(T_{{\rm max},i})^2$ is a small regularization parameter and $\kappa$ determines how small $\lambda$ is in relation to ${\rm max}(T_{{\rm max}})$. We choose $\kappa = 10^{-8}$ for the LVA + ACS thruster configuration and $\kappa = 10^{-6}$ for the ACS thruster configuration. The regularization parameter changes based on the size of ${\rm max}(T_{{\rm max},i})$ where the problem becomes ill-conditioned if $\kappa$ is too small and biases the delivered thrust if it is too large. The thrust allocation minimizes force error, has a throttle penalty, and does not minimize propellant. We solve \eqref{eq: beta Approach A} with a regularized, bounded least-squares solver in MATLAB's \texttt{lsqlin} and where $\bm T_{{\rm max}}$ is the vector of max thrust per thruster. Let $\bm \beta^*$ be the allocation produced after solving \eqref{eq: beta Approach A}. The solution produced by the least-squares solver $\bm T_{\rm actual} = {\bm {AM\beta^*}}$ is not always aligned  with the commanded thrust $\bm T^\mathcal{B}$ and may differ in magnitude and direction because the least-squares solver returns the closest thrust to the commanded thrust which may not align with the same direction. We term the amount by which the actual output thrust misses the commanded thrust $\|\bm T_{\rm actual}- \bm T^\mathcal{B}\|$ as the shortfall thrust. The shortfall thrust can also be expressed as a percentage:
\begin{align}
    {\rm SF} = \frac{\|\bm T_{\rm actual}- \bm T^\mathcal{B}\|}{\|\bm T^\mathcal{B}\|}100\%\;.
    \label{eq: shortfall}
\end{align}

\subsection{Thrust Allocation for the Finite-Burn Results} \label{sec: thruat alloc}
Let ${\bm p}^*$ denote the optimal parameter vector returned by the finite-burn optimization.
The above minimization needs to be solved at each time-step over the initial and final burn. For each instant in time during the initial burn, $t \in [0,p_1^*]$, we can determine the desired body-frame thrust as:
\begin{equation*}
    {\bm T}^{\mathcal{B}}(t) =
    {\bm R}_{\mathcal{I}} ^{\mathcal{B}} (\bar {\bm q} (t))
    \begin{bmatrix}
        p_2^* \\
        p_3^* \\
        p_4^*
    \end{bmatrix}\;,
\end{equation*}
and solve \eqref{eq: beta Approach A} to determine the corresponding thrust allocation.
Similarly, for the final burn during the period of time $t \in[p_1^*+p_5^*,p_1^*+p_5^*+p_6^*]$ the commanded body-frame thrust is
\begin{equation*}
    {\bm T}^{\mathcal{B}}(t) =
    {\bm R}_{\mathcal{I}} ^{\mathcal{B}} (\bar {\bm q} (t))
    \begin{bmatrix}
        p_7^* \\
        p_8^* \\
        p_9^*
    \end{bmatrix}\;,
\end{equation*}
and we can solve \eqref{eq: beta Approach A} to determine the corresponding thrust allocation.
For both burns, the orientation $\bar {\bm q}(t)$ is determined by the pointing constraints, as will be discussed shortly.
Once the thrust is allocated, \eqref{eq:torque_thrusters} is used to determine the resulting torque imparted by the thrusters to the S/C, ${\bm \tau}_{\rm thrusters}$. The required net torque to maintain the desired pointing profile is ${\bm \tau}_{\rm pointing}$ and its computation will also be discussed shortly. Given ${\bm \tau}_{\rm thrusters}$ and ${\bm \tau}_{\rm pointing}$, the required reaction wheel torque considering \eqref{eq:EulersEq} and \eqref{eq:torque_wheels} is:
\begin{align}
   {\bm \tau}_{\rm rws} &=\bm \tau_{\rm pointing}-{\bm \tau}_{\rm thrusters} \label{eq: taurws = tau point} \\
    \sum_{i=1}^M {\bm R}_{\mathcal{W}_i}^{\mathcal{B}} \begin{bmatrix}
        0 \\ 0 \\ \tau_i
    \end{bmatrix}  &= \bm \tau_{\rm pointing} - \sum_{i = 1}^N {\bm r}_{i/G} \times  {\bm R}_{\mathcal{T}_i}^{\mathcal{B}}  \begin{bmatrix} \beta_i  \\  0 \\ 0 \end{bmatrix} T_{{\rm max},i}\;.
\end{align}
Again, a similar control allocation problem can be posed. Let ${\bm m} = [\tau_1, \ldots, \tau_M]^\top$ be a vector that stacks all of the reaction wheel torques. The total reaction-wheel torque can then be expressed as:
\begin{equation*}
    {\bm \tau}_{\rm rws} =  \sum_{i=1}^M {\bm R}_{\mathcal{W}_i}^{\mathcal{B}} \begin{bmatrix}
        0 \\ 0 \\ \tau_i
    \end{bmatrix}  = {\bm B}{\bm m}  \;,
\end{equation*}
where,
\begin{align*}
    {\bm B} =
    \begin{bmatrix}
         {\bm R}_{\mathcal{W}_1}^{\mathcal{B}}{\bm d}_3 &
         \cdots &
         {\bm R}_{\mathcal{W}_M}^{\mathcal{B}}{\bm d}_3
    \end{bmatrix}
    \in \mathbb{R}^{3 \times M}\;,
\end{align*}
is a reaction-wheel effectiveness matrix and ${\bm d}_3 = [0, 0, 1]^\top$. As with the thrust, the reaction wheel allocation is continuously computed throughout the burns, and also during the coast segment. We check to see if the thrust allocator can maintain the reaction wheel torque under the maximum $\tau_{\rm rws, {{\rm max}}}$ while delivering the commanded thrust for the entire transfer and say the transfer is feasible if it satisfies this requirement. If it does not satisfy the requirement, then the orbit transfer is infeasible, we have a shortfall thrust, and under Approach A we have no solution with the $T_{{\rm max}}$ used; in this case we modify $T_{{\rm max}}$ to find a feasible solution as will be discussed in another section. The reaction wheel torques can be determined in a least-squares sense as:
\begin{align}
    {\bm m} = {\bm B}^\dagger {\bm \tau}_{\rm rws}\;,
    \label{eq: m_thrusters}
\end{align}
where ${\bm B}^\dagger$ denotes the Moore--Penrose pseudoinverse leading to the minimum-norm wheel torque. After allocation the propellant consumed is:
\begin{align}
    m_p &= \frac{1}{g}\int^{t_{\rm f}} _0 \sum_{i=1}^N \frac{T_{{\rm max},i}}{I_{{\rm sp},i}}\beta_i(t) {\rm d}t  \label{eq:m_prop}
    \geq m_{\rm fb}\;,
\end{align}
where $m_p\geq m_{\rm fb}$ when the commanded thrust is delivered without shortfall. In addition to quantifying reaction wheel effort $E_{\rm rws}$ for the cost function, we also quantify power consumed as \cite{votel2012comparison}:
\begin{align}
    P_{\rm rws} &= \rho_1\tau+\rho_2h^{\rho_3} \label{eq: rws power}\\
    h(t) &= h_0-\int_0^{{t}}\tau \rm{d}\sigma\;,
\end{align}
where $\tau$ ($\rm N\cdot m$) is the torque, $h$ ($\rm N\cdot m\cdot s$) is the angular momentum of the reaction wheel, $h_0 = 0$ is the initial angular momentum and the reaction wheels start at rest. $\rho_1$ ($\rm W/(N\cdot m$)) is a torque efficiency scaling factor, $\rho_2$ (${\rm W/(N\cdot m\cdot s)}^{\rho_3}$) is a coefficient scaling idle power, and $\rho_3$ is a dimensionless nonlinear friction growth term. Votel and Sinclair \cite{votel2012comparison} then use empirical data from 20 different reaction wheels to curve fit an equation where the numerical values become $\rho_1 = 1000$, $\rho_2 = 4.51$, and $\rho_3 = 0.47$. In this paper, the power consumed is then:
\begin{align}
    P_{\rm rws} &= \sum^M_{i=1} \left(\rho_1| \tau_i|+\rho_2|h_i|^{\rho_3}\right) \label{eq: power rws ours}\;.
\end{align}
\subsection{Enforcing Pointing Constraints}\label{sec: pointing app 1}
Given the trajectory from the finite-burn ${\bm r}(t)$, we can compute the direction to the target from \eqref{eq: d}. To find the required pointing torque $\bm \tau_{\rm pointing}$ to rotate the spacecraft towards the desired pointing vector, we begin by taking the derivatives of \eqref{eq: d}. First we redefine $\bm d(t)$ as:
\begin{align}
    \bm g(t) &= \bm{c}(t) - \bm{r}(t) \\
    \bm{d}(t) &= \frac{\bm g(t)}{\|\bm g(t)\|} = \frac{\bm g }{\sqrt{\bm g \cdot \bm g}} \label{eq: d-inertial} \;.
\end{align}
Taking the derivative using the product and chain rule:
\begin{align}
    \frac{\rm d}{\rm{d}t} (\bm d)&=  \frac{\rm d}{\rm{d}t}\left(\frac{1}{\|\bm g\|}\right) \bm g+\frac{1}{\|\bm g\|}\frac{\rm d}{\rm{d}t}(\bm g)\\
    &= \left(-\frac{1}{\|\bm g\|^2}\frac{\rm d}{\rm{d}t}\left(\|\bm g\|\right)\right)\bm g+ \frac{\dot{\bm g}}{\|\bm g\|} \label{eq: chain rule d}\;.
\end{align}
The derivative of the Euclidean norm of a time-varying vector is:
\begin{align}
    \frac{\rm d}{{\rm d}t}||{\bm g}|| &=\frac{\bm g\cdot \dot{\bm {g}}}{||\bm g||}\;.
    \label{eq: Euc norm vec}
\end{align}
Substituting \eqref{eq: Euc norm vec} into \eqref{eq: chain rule d} and factoring:
\begin{align*}
     \frac{\rm d}{\rm{d}t} (\bm d)&=\left[-\frac{\bm g \cdot \dot{\bm g}}{\|\bm g\|^3}\right]\bm g+ \frac{\dot{\bm g}}{\|\bm g\|}\\
     &= \frac{1}{\|\bm g\|}\left[-\frac{\bm g \cdot \dot{\bm g}}{\|\bm g\|^2}\bm g+ {\dot{\bm g}}\right]\;.
\end{align*}
Substituting in \eqref{eq: d-inertial} and converting the dot product to matrix form with $\bm a \cdot \bm b = \bm a^\top\bm b$:
\begin{align*}
    \frac{\rm d}{\rm{d}t} (\bm d)&=\frac{1}{\|\bm g\|}\left[-\frac{(\bm g^\top  \dot{\bm g})\bm d}{\|\bm g\|}+ {\dot{\bm g}}\right]\\
    &=\frac{1}{\|\bm g\|}\left[-{(\bm d^\top  \dot{\bm g})\bm d}+ {\dot{\bm g}}\right]
\end{align*}
We can then factor $\dot{\bm g}$ where the scalar can be moved and the matrix products regrouped:%
\begin{align}
     \frac{\rm d}{\rm{d}t} (\bm d)&=\frac{1}{\|\bm g\|}\left[-{(\bm d  \bm d^\top)\dot{\bm g}}+ {\dot{\bm g}}\right]\\
      \dot{\bm{d}}& = \frac{1}{\|\bm g\|}\left[\bm 1_{3\times 3}-\bm d  \bm d^\top\right]{\dot{\bm g}}
      \label{eq: ddot fin}
\end{align}
The second derivative is then calculated as:
\begin{align*}
    \ddot{\bm{d}} &= \frac{{\rm d}}{\rm{d}t}\left[\frac{1}{||\bm g||}\right](\bm 1_{3\times 3}-\bm d \bm d^\top)\dot{\bm g}+\frac{1}{||\bm g||}\frac{\rm{d}}{\rm{d}t}\left[(\bm 1_{3\times 3}-\bm d \bm d^\top)\right]\dot{\bm g} + \frac{1}{||\bm g||}(\bm 1_{3\times 3}-\bm d \bm d^\top)\ddot{\bm g}\\
    &= \frac{-\bm g \cdot \dot{\bm g}}{||\bm g||^3}(\bm 1_{3\times 3}-\bm d \bm d^\top)\dot{\bm g}-\frac{1}{||\bm g||}(\dot{\bm{d}} \bm d^\top +\bm d \dot{\bm{d}}^\top)\dot{\bm g} + \frac{1}{||\bm g||}(\bm 1_{3\times 3}-\bm d \bm d^\top)\ddot{\bm g}\;.
\end{align*}
Substituting in \eqref{eq: d-inertial} and \eqref{eq: ddot fin} and converting dot products to matrix form produces:
\begin{align*}
     \ddot{\bm{d}}
     &= \frac{1}{||\bm g||} \left[(\bm 1_{3\times 3}-\bm d{\bm{d}}^\top)\ddot{\bm g}-(\bm d^\top \dot{\bm g})\dot{\bm{d}}-(\dot{\bm{d}}\bm d^\top+\bm d\dot{\bm{d}}^\top)\dot{{\bm g}} \right]\\
     &= \frac{1}{||\bm g||}\left[ (\bm 1_{3\times 3}-\bm d{\bm{d}}^\top)\ddot{\bm g}-(2\dot{\bm{d}}\bm d^\top+\bm d\dot{\bm{d}}^\top)\dot{{\bm g}} \right]\;,
\end{align*}
where $(\bm d ^\top\dot{\bm g})\dot{\bm{d}} = (\dot{\bm{d}}\bm d^\top)\dot{\bm g}$. Next we restate \eqref{eq:EulersEq} (Euler's equation) here to find the desired angular  acceleration ($\bm \alpha^\mathcal{B}_{\mathcal{I},\rm des}$):
\begin{align*}
   \bm \tau_{\rm pointing} = \bm J \bm \alpha^\mathcal{B}_{\mathcal{I},\rm des} +\bm \omega^\mathcal{B}_{\mathcal{I},\rm des}\times \bm J\bm \omega^\mathcal{B}_{\mathcal{I},\rm des} \;.
\end{align*}
Since $\bm d$ is in the inertial frame and we must convert the arbitrary body frame boresight vector $\bm s^\mathcal{B}$ into the inertial frame:
\begin{align}
    \bm s & = {\bm R}^{\mathcal{I}}_{\mathcal{B}}\bm s^\mathcal{B} \;,
    \label{eq: s_inertial}
\end{align}
where ideally we want $\bm s = \bm d$. Taking the derivative of this by applying the direction cosine matrix (DCM) kinematic differential equation $\dot{\bm R}^{\mathcal{I}}_{\mathcal{B}} = \bm \omega_{\mathcal{I}}^{\mathcal{B}} \times {\bm R}^{\mathcal{I}}_{\mathcal{B}} = \tilde{\bm{\omega}}_{\mathcal{I}}^{\mathcal{B}}{\bm R}^{\mathcal{I}}_{\mathcal{B}}$ (where the cross-product operation acts column-wise), substituting in \eqref{eq: s_inertial}, and recognizing that $\dot{\bm s}^\mathcal{B}=0$:
\begin{align}
    \frac{\rm d}{\rm{d}t}\bm d &=  \frac{\rm d}{\rm{d}t}(\bm {s}) = \frac{\rm d}{\rm{d}t}({\bm R}^{\mathcal{I}}_{\mathcal{B}}\bm s^\mathcal{B}) \\
    &= \dot{{\bm R}^{\mathcal{I}}_{\mathcal{B}}}\bm s^\mathcal{B}+{\bm R}^{\mathcal{I}}_{\mathcal{B}}\dot{\bm s}^\mathcal{B}\\
    & = \bm \omega \times {\bm R}^{\mathcal{I}}_{\mathcal{B}} \bm s^\mathcal{B} \label{eq: d-inertial omega}\\
    & = (\tilde{\bm \omega}\bm R^\mathcal{I}_\mathcal{B})\bm s^\mathcal{B}\\
     &= \bm \omega \times \bm d \label{eq: ddot inertial}\\
      \dot{\bm d}  &= \tilde{\bm \omega}\bm d  \;,
\end{align}
Next we pre-multiply both sides of \eqref{eq: ddot inertial} with the cross product of $\bm d$. Then we apply the vector triple product identity $\bm a\times(\bm b\times \bm c) = \bm b(\bm a\cdot \bm c)-\bm c(\bm a\cdot \bm b)$  and the DCM kinematic equation to rearrange for $\bm \omega$ in \eqref{eq: ddot inertial} and choosing (by design) that there is no roll in the S/C. To achieve no roll we must set the roll rate $\bm \omega \cdot \bm d = 0$:
\begin{align}
    \label{eq: omegaI1}
    \bm d \times \dot{\bm{d}}  &=\bm d \times (\bm \omega\times \bm d)\\
    &= \bm \omega(\bm d \cdot \bm d)- \bm d(\bm d\cdot \bm \omega)\\
    \bm \omega &= \bm d \times \dot{\bm{d}}  \label{eq: omegaI2} \\
    \bm \omega & = \tilde{\bm{d}}\dot{\bm{d}} \;.
    \label{eq: omegaI}
\end{align}
Next we convert the inertial angular velocity to the body frame with ${\bm R}^{\mathcal{B}}_{\mathcal{I}} = ({\bm R}^{\mathcal{I}}_{\mathcal{B}})^\top $:
\begin{align}
         \bm \omega_{\rm des}^\mathcal{B} &= {\bm R}^{\mathcal{B}}_{\mathcal{I}} \bm \omega \label{eq: omega_des}\\
     & = {\bm R}^{\mathcal{B}}_{\mathcal{I}} \tilde{\bm{d}}\dot{\bm{d}} \;,
\end{align}
where the initial tracking rate is $\bm \omega_{\rm des}^\mathcal{B}(t_0) = {\bm R}^{\mathcal{B}}_{\mathcal{I}}(\bar{\bm q}_0) \tilde{\bm{d}}_0\dot{\bm{d}}_0$.
Taking the derivative of \eqref{eq: omega_des} using the product rule produces:
\begin{align}
\label{eq: omega_des_dot}
    \dot{\bm{\omega}}_{\rm des}^\mathcal{B} = \bm \alpha^\mathcal{B}_{\rm des} = \frac{\rm d}{{\rm d} t}({\bm R}^{\mathcal{B}}_{\mathcal{I}}) \bm \omega+({\bm R}^{\mathcal{B}}_{\mathcal{I}})\dot{\bm \omega} \;.
\end{align}
Starting with the second term and using \eqref{eq: omegaI2} we have:
\begin{align*}
    \dot{\bm \omega} &= \frac{\rm d}{{\rm d} t}(\bm d \times \dot{\bm{d}} )
     = \bm d \times \ddot{\bm{d}} \;.
\end{align*}
Next we take the derivative of $\dot{\bm{d}}$ in \eqref{eq: d-inertial omega} by applying the chain-rule, the DCM kinematic equation, and \eqref{eq: s_inertial}:
\begin{align}
    \ddot{\bm{d}} &= \dot{\bm{\omega}}\times{\bm R}^{\mathcal{I}}_{\mathcal{B}}\bm s^\mathcal{B}+\bm \omega\times\dot{\bm R}^{\mathcal{I}}_{\mathcal{B}}\bm s^\mathcal{B}\\
    &= {\bm{\alpha}}\times{\bm R}^{\mathcal{I}}_{\mathcal{B}}\bm s^\mathcal{B}+\bm \omega\times(\bm \omega \times {\bm R}^{\mathcal{I}}_{\mathcal{B}}\bm s^\mathcal{B})\\
    &= {\bm{\alpha}}\times{\bm d}+(\bm \omega\times(\bm \omega \times \bm d)) \label{eq:d_doubledot} \;.
\end{align}
Next we apply the triple product identity on the last term to get $(\bm \omega\times(\bm \omega\times \bm d)) = \bm \omega(\bm \omega\cdot \bm d) - \bm d(\bm \omega\cdot \bm \omega) = - \bm d(\bm \omega\cdot \bm \omega)$ where $\bm \omega$ is orthogonal to $\bm d$ by the no roll choice in \eqref{eq: omegaI1} so that $ (\bm \omega\cdot \bm d)  = 0$. Pre-multiply \eqref{eq:d_doubledot} by cross product with ${\bm d}$:
\begin{align*}
  \bm d \times  \ddot{\bm{d}} &=\bm d \times ({\bm{\alpha}}\times{\bm d}) + \bm d \times  - \bm d(\bm \omega\cdot \bm \omega)\\
  & = \bm d \times ({\bm{\alpha}}\times{\bm d})  \;,
\end{align*}
where $ \bm d \times  - \bm d(\bm \omega\cdot \bm \omega) = - (\bm \omega\cdot \bm \omega) (\bm d \times \bm d)  = 0$.  Then use the triple product identity again:
\begin{align*}
   \bm d \times ({\bm{\alpha}}\times{\bm d}) &= {\bm{\alpha}}(\bm d \cdot \bm d) - \bm d (\bm d \cdot {\bm{\alpha}}) \;.
\end{align*}
Since $\bm d$ is a unit vector, $\bm d \cdot \bm d =1$. Since we have chosen to enforce zero roll of the spacecraft, we recognize that $\bm d \cdot {\bm{\alpha}}$ is the projection of the angular acceleration onto the boresight vector and thus represents a purely rotational effect upon the spacecraft. If $\bm d \cdot {\bm{\alpha}} \neq 0$ then the spacecraft will be free to roll about the boresight vector at any speed. If $\bm d \cdot {\bm{\alpha}} = 0$ then the spacecraft will be restricted in rolling. With this we arrive at the desired inertial angular acceleration ${\bm{\alpha}}_{\rm des}$:
\begin{align}
    {\bm{\alpha}}_{\rm des} & = \bm d \times \ddot{\bm{d}}
    = \tilde{\bm{d}} \ddot{\bm{d}}
    \label{eq: alphaI}\;.
\end{align}
Revisiting \eqref{eq: omega_des_dot} and focusing on the first term we apply the DCM kinematic equation, use that for skew-symmetric matrices $\tilde{\bm \omega}^\top = -\tilde{\bm \omega}$, transposing a product of matrices reverses the order $(\bm A \bm B)^\top = \bm B^\top \bm A^\top$, and regrouping the matrix:
\begin{align*}
    \frac{\rm d}{{\rm d} t}\left[{\bm R}^{\mathcal{B}}_{\mathcal{I}}\right] \bm \omega &= (\tilde{\bm{\omega}}{\bm R}^{\mathcal{I}}_{\mathcal{B}})^\top\bm \omega_{\rm des}\\
    &= -{\bm R}^{\mathcal{B}}_{\mathcal{I}}({\bm{\omega}}\times\bm \omega_{\rm des})\\
    &= - \tilde{\bm{\omega}}^\mathcal{B}({\bm R}^{\mathcal{B}}_{\mathcal{I}}\bm \omega_{\rm des})\;.
    \end{align*}
 Now we can substitute in \eqref{eq: omega_des} to produce:
\begin{align}
      \frac{\rm d}{{\rm d} t}\left[{\bm R}^{\mathcal{B}}_{\mathcal{I}}\right] \bm \omega &= -\bm \omega^\mathcal{B} \times \bm \omega_{\rm des}^\mathcal{B}\;.
      \label{eq: dRw}
\end{align}
Substituting \eqref{eq: alphaI} and \eqref{eq: dRw} into \eqref{eq: omega_des_dot} we produce our desired angular acceleration vector $\bm \alpha_{\rm des}$ as:
\begin{align*}
    \bm \alpha_{\rm des}^\mathcal{B} =  \bm R^ {\mathcal{B}}_{\mathcal{I}}\bm \alpha- \bm \omega^\mathcal{B} \times \bm \omega_{\rm des}^\mathcal{B} \;,
\end{align*}
where we recognize that for path planning $\bm \omega ^\mathcal{B}\times \bm \omega_{\rm des}^\mathcal{B} =0$ because the desired angular velocity and the actual angular velocity are the same.
We can define our pointing (feedforward) torque using \eqref{eq:EulersEq} as:
\begin{align*}
    \bm \tau_{\rm pointing}^\mathcal{B}  = \bm J \bm \alpha^\mathcal{B} _{\rm des} + \bm \omega^\mathcal{B}  \times (\bm J \bm \omega^\mathcal{B} )\;.
\end{align*}
 With this we have our baseline for Approach A, but we have no guarantees that the S/C after thruster allocation will reach the target position on the second orbit. Thus, we place a pause on Approach A and introduce Approach B, where we introduce the bounds on the torques needed for the feedback loop of Approach A.

\subsection{Approach B: Coupled Refinement with Constrained Orientation (A Direct Shooting Method)}
Building upon Section \ref{Sec: Approach A}, we integrate the torques and thruster allocation into our optimization formulation. First, we revisit our cost function \eqref{eq:cost} where we set $w_M = 0.5$ instead of zero for this approach because the reaction wheels will be simulated within the optimizer. Additionally, we integrate \eqref{eq: mdot} and solve for the thrust to account for the changing mass between each iteration allowing the optimizer to ``see the fuel cost'' as it changes the values of $\bm p$ and account for different $I_{\rm sp}$ values of individual thrusters:
\begin{align}
    m_0-m(t_{\rm f}) = \int_0^{{t_{\rm f}} } \left(\sum^N_{i=1}\frac{T_i(t)}{{I_{{\rm sp},i}}g}\right){\rm d}t\;.
    \label{eq: mdot integrated}
\end{align}
We replace the impulse term in \eqref{eq:cost} with \eqref{eq: mass_ideal} and its mass term with \eqref{eq: mdot integrated}:
\begin{align*}
        J({\bm u}(\cdot) )= w_T{\rm max}(I_{{\rm sp},i})g \left(m_0-m(t_{\rm f})\right)  +\int_0^{t_{\rm f}} \left( w_M\sum_{i=1}^M  |\tau_i(t)| \right)  {\rm d}t\;,
\end{align*}
where we have the same $\rm N\cdot s$ units from before.
Now we need to normalize our cost function to allow for better numerical conditioning by dividing our cost function terms by ${\rm max}(I_{{\rm sp},i})gm_0$ where we use the maximum $I_{\rm sp}$ per thruster configuration. We use the maximum $I_{\rm sp}$ value where each thruster's $I_{\rm sp}$ is already in \eqref{eq: mdot integrated} and we can use a constant term to normalize it and the first term becomes the propellant burned as a fraction of the initial mass:
\begin{align*}
        J({\bm u}(\cdot) )&= \frac{1}{m_0}w_T \left(m_0-m(t_{\rm f})\right)  +\frac{1}{{\rm max}(I_{{\rm sp},i})gm_0}\int_0^{t_{\rm f}} \left( w_M\sum_{i=1}^M  |\tau_i(t)| \right)  {\rm d}t\;,
\end{align*}
where the normalizing terms are constant and the cost becomes dimensionless.

We use the same constraint formulation as in Sec. \ref{Sec: Approach A} where we use the actual thrust produced within the optimizer. The thrusts for each burn $p_2$--$p_4$ and $p_7$--$p_9$ are requests to the thruster allocator equation \eqref{eq: beta Approach A} which does not constrain thrust shortfall. Additionally, we need to determine where to place the reaction wheel torque constraint given in \eqref{eq: taurw}. We could place the constraint  directly into \texttt{fmincon}, but that would be computationally expensive. Instead, we  place the constraint closer to the torque calculations as defined in \eqref{eq: beta Approach A} where we use the linear least-squares calculation for $\beta$. First we define the maximum torque produced by each thruster using the values defined in Table \ref{tab:thrusters} as:
\begin{align}
    \bm H &=  \left[T_{{\rm max},1}\left(\bm r_{{1/G}} \times \bm T_{{\rm dir},1}\right), \ldots,T_{{\rm max},N}\left(\bm r_{{N/G}} \times \bm T_{{\rm dir},N}\right)\right],
    \label{eq: H}
\end{align}
where $\bm H$ is a $3\times N$ matrix. We can rewrite \eqref{eq:torque_thrusters}  using Table \ref{tab:thrusters} as:
\begin{align}
        {\bm \tau}_{\rm thrusters} &= \sum_{i = 1}^N {\bm r}_{i/G} \times  {\bm R}_{\mathcal{T}_i}^{\mathcal{B}}  \begin{bmatrix} T_i  \\  0 \\ 0 \end{bmatrix} \\
        &= \sum^N_{i=1} {\bm r}_{i/G} \times T_{{\rm max},i}\beta_i\bm T_{{\rm dir},i}  \label{eq: TmaxBeta}\;.
\end{align}
Then we use \eqref{eq: H} to further simplify \eqref{eq: TmaxBeta}:
\begin{align}
    {\bm \tau}_{\rm thrusters} &= \sum^N_{i=1} T_{{\rm max},i}\left({\bm r}_{i/G} \times \bm T_{{\rm dir},i}\right)\beta_i \\
    &= \bm{ H\beta} \label{eq: tau thrust beta}\;.
\end{align}
 Plugging \eqref{eq: tau thrust beta} into \eqref{eq: m_thrusters} with \eqref{eq: taurws = tau point}:
 \begin{align}
     \bm m &= \bm B^\dagger \left(\bm \tau_{\rm pointing} - \bm H \bm \beta\right)\\
     &=\bm B^\top \left(\bm \tau_{\rm pointing} - \bm H\bm \beta\right)\;,
     \label{eq: m rearranged}
 \end{align}
 where $\bm B^\dagger = \bm B^\top$ because the reaction wheels lie along the body axes. We can then rearrange \eqref{eq: taurw} with \eqref{eq: m rearranged} as:
\begin{align}
    -\tau _{\rm rws , {\rm max}}\bm{1}&\leq \bm m \leq    \tau _{\rm rws , {\rm max}}\bm{1} \\
    -\tau _{\rm rws , {\rm max}}\bm{1}&\leq \bm \tau_{\rm pointing} - \bm H \bm\beta \leq    \tau _{\rm rws , {\rm max}}\bm{1} \label{eq: tau const}\;,
\end{align}
which is only imposed during the burns due to the coasts having negligible torque values.
Now we can rearrange \eqref{eq: tau const} to define our constraint in the form of $\bm A\bm x \leq \bm b$ where $\bm A = [\bm H; -\bm H]$, $\bm x = \bm {\beta}$, and $\bm b = [\bm \tau_{\rm pointing} +\bm \tau_{\rm rws , {\rm max}};\bm \tau_{\rm rws , {\rm max}} - \bm \tau_{\rm pointing}]$ where $\bm \tau_{\rm rws , {\rm max}}$ is a $M\times1$ vector containing the max reaction wheel torque value for each entry. With this we can reuse the formulation from \eqref{eq: beta Approach A} with our new constraint.  We incorporate Secs. \ref{sec: thruat alloc} and \ref{sec: pointing app 1} into our system dynamics and the full system is used in the optimizer as given in Sec. \ref{sec: ss dyn}. Additionally, fuel is minimized directly by \texttt{fmincon}, thus we indirectly influence the thrust allocation towards the minimum fuel allocation when we integrate it into the optimizer.

Now we have two options for the initial guess for this approach; we can use the same initial guess defined in \eqref{eq: p_guess Approach A} or we can use the output of the first approach's \texttt{fmincon} as a warm start for the second approach. We present both cases so that the reader may determine which is best for their use case.

These reformulations of our problem present a coupled version of the first approach, where we strictly track the pointing vector, account for the reaction wheel torque maximum in the burns, and thrust allocation within the optimizer. The torques during the coast durations are sufficiently small to not require strict constraints and fall below the maximum as shown in Sec. \ref{sec:results}.

\subsection{Approach A Revisited: Orientation-Aware Thrust Bound} \label{sec: orientation}
Returning to our discussion of Approach A, we now must address the thrust shortfall that may occur when the commanded thrust is outside of the achievable thrust. The thrust shortfall is caused by $T_{{\rm max}}$ being initially set for the largest thrust along the LVA thruster direction $T_{{\rm max}} = 759.6$ N. This thrust is only achievable when the S/C is oriented such that the LVA is aligned with the reference thrust. To produce a thrust that is achievable along the orientation required to satisfy the pointing constraints the $T_{\rm max}$ value should be reduced. We determine an appropriate $T_{\rm max}$ value through an iterative, orientation-aware, approach.
Each new choice of $T_{\rm max}$ sets the constraints for the finite-burn solution, producing an updated burn-coast-burn profile encapsulated by an updated parameter $\bm p^*$. The orientation-aware procedure is outlined as follows. First, we revisit \eqref{eq: R_qIB} where we sample the thrust over $n$ points per burn as $\bm R^\mathcal{B}_{\mathcal{I}}(\bar{\bm{q}}_k)$.
We define the body frame thrust direction as:
\begin{align*}
    \bm g_{j,k} =\bm R^\mathcal{B}_{\mathcal{I}}(\bar{\bm{q}}_{j,k})\frac{\bm T_j}{\|\bm T_j\|}, \quad j=0,{\rm f},\quad k = 1,\ldots,n\;,
\end{align*}
where $\bm T$ is either $\bm T_0$ or $\bm T_{\rm f}$, depending on which burn is being sampled.
Then we can solve for the thrust allocation ${\bm \beta}_{j,k}$ at each corresponding point, along with the reaction wheel torques, using \eqref{eq: beta Approach A} and \eqref{eq: tau const}. With this result we can test if the thrust asked for can be delivered within a tolerance shortfall percent $\zeta = 10^{-4}$:
\begin{align}
    \| \bm \Psi_{j,k}(T) -  T \bm{g}_{j,k}\|&\leq {\zeta}T, \quad j=0,{\rm f} \quad k = 1,\ldots,n \label{eq: T cap}\\
      \bm \Psi_{j,k}(T) &= \bm {AM}{\hat{ \bm  \beta}}  \;,
\end{align}
where $k$ indexes over $n = 40$ samples, $j$ indexes the initial burn $(j = 0)$ or the final burn $(j={\rm f})$, and $\bm \Psi_{j,k}(T)$ produces the actual thrust vector in the body frame, after control allocation, where $\hat{\bm{\beta}}$ is the solution of \eqref{eq: beta Approach A} and \eqref{eq: tau const} with $\bm T^\mathcal{B} = T\bm g_{j,k}$. The allocation evaluated at $T$ is $\hat{\bm{\beta}}$ for the trial request $T \bm{g}_{j,k}$. We hold the commanded direction static, and bisection iterates over the trial thrust magnitude $T$ to find the largest value which can pass \eqref{eq: T cap} within the tolerance. In other words, a value of $T$ that satisfies \eqref{eq: T cap} is guaranteed to be achievable (within the tolerance $\zeta$) in the body-frame direction $\bm{g}_{j,k}$.

Next we take the sum of all thrusters as the initial max value for the bisection method as $\sum^N_{i=1} T_{{\rm max},{i}}$, where $ T_{{\rm max},i}$ is from \eqref{eq: T_max matrix} and the bounds are $[0, \sum^N_{i=1} T_{{\rm max},i}]$ where we find the largest thrust value which satisfies \eqref{eq: T cap}. Note that $\sum^N_{i=1} T_{{\rm max},i}$ is not an achievable thrust magnitude (considering allocation) but it is a valid upper bound. Each round of the bisection method uses \eqref{eq: T cap} to set subsequent lower/upper bounds. For instance, if the first iteration produces a thrust that passes \eqref{eq: T cap} then this new thrust becomes the new lower bound and we discard the old one (if not, then it becomes the upper bound). In this manner, we proceed until we have iterated with bisection a fixed number of times.
The resulting $T$ for each $j=0,{\rm f}$, $k = 1,\ldots,n$ is denoted:
\begin{align*}
    T_{{\rm cap},j,k} &= {\rm max}\bigg\{T \in \left[0,\sum^N_{i=1}T_{{\rm max},i}\right]
    ~~
    {\rm such~that}
    ~~
    \eqref{eq: T cap} \quad {\rm holds} \bigg\} \;,
\end{align*}
and this value satisfies $ \|\bm  \Psi_{j,k}(T_{{\rm cap},j,k})\|\approx T_{{\rm cap},j,k}$. We do this over each sample and keep the minimum thrust value over all the samples from both burns:
\begin{equation}
T_{{\rm max}} = \min( T_{{\rm cap},j,k}~\text{for all}~j=0,{\rm f}, k = 1,\ldots,n)\;.
\label{eq:tcapmax}
\end{equation}
Thus, at the $l$th iteration of the outer loop the bound is updated as $ \bar{{T}}_{l+1} = T_{{\rm max}}$ from \eqref{eq:tcapmax}. At each new iteration of the outer $T_{{\rm max}}$ loop, we use the output of the previous iteration's finite burn solution ${\bm p}^*$ to construct a new parameter guess $\bm p_{\rm guess}$. Let  $s_l = {\bar{{T}}_l}/{\bar{{T}}_{l+1}}$ be a scale factor comparing the current and previous thrust bounds and ${\bar{{T}}_{l+1}}$ is the bound updated after the shortfall thrust test below. The guess is constructed by updating the parameters according to:
\begin{align*}
    p_i &\gets s_lp_i, \quad i = 1,6\\
    p_5 &\gets t_{\rm f}-p_1-p_6\\
    p_j &\gets \frac{p_j}{s_l}, \quad j = 2,3,4 \quad {\rm and} \quad j = 7,8,9 \;.
\end{align*}
The above update leads to increasing burn times with lower thrust values.
The above scaling preserves the impulse \eqref{eq: impulse}:
\begin{align*}
    \bm I_0 = [p_2,p_3,p_4]^\top p_1\;,
\end{align*}
where scaling produces:
\begin{align*}
    \bm I_{s_l,0} = \frac{1}{s_l}[p_2,p_3,p_4]^\top s_l p_1\;.
\end{align*}
The shortfall thrust percent \eqref{eq: shortfall} is expressed, for each sample $k = 1,\ldots,n$ and burn sequence $j=0,{\rm f}$, as
\begin{align*}
    {\rm SF}_{j,k} = \frac{\|{\bm {AM\beta}}_{j,k}- \|\bm T_j\|\bm g_{j,k}\|}{\|\bm T_j\|}100\%\;.
\end{align*}
We continue to iterate with different values of $T_{\rm max}$ in the outer loop of Approach A until we satisfy:
\begin{align*}
    {\rm SF}_{j,k}\leq \eta100\%, \quad j=0,{\rm f}, \quad k = 1,\ldots,n\;,
\end{align*}
where $\eta = 10^{-3}$ is a tolerance. If the constraint is not satisfied we modify $\bar{{T}}_{l+1}$:
\begin{align*}
    \bar{{T}}_{l+1} \gets \min\left( \bar{{T}}_{l+1},(1- \eta)\bar{{T}}_l\right)\;,
\end{align*}
where we take the minimum of $\bar{{T}}_{l+1}$ and $(1- \eta)\bar{{T}}_l$ to ensure that a new lower $\bar{{T}}_{l+1}$ is tested on each outer loop. This is needed because $T_{\rm max}$ from \eqref{eq:tcapmax} can satisfy $T_{\rm max}\geq\bar{{T}}_l$, so we ensure that the bound reduces by at least a fraction $\eta$.
We define an additional metric to judge the performance of this loop which we will call the  wasted thrust percent (WT):
\begin{align*}
     {\rm WT}_{j,k} &= \frac{\sum^N_{i = 1} T_{i,j,k} - {\bm g_{j,k}}^\top\bm{AM}{\bm \beta_{j,k}}}{\sum^N_{i = 1} T_{i,j,k}} 100\% \quad k = 1,\ldots,n, \quad j=0,{\rm f} \;,
\end{align*}
where $T_{i,j,k} = \beta_{i,j,k}T_{{\rm max},{i}}$ is the thrust produced by the $i$th thruster. For Approaches A and B we calculate the change in velocity $\Delta v$ with:
\begin{align*}
    \Delta v = \int^{t_{\rm f}}_0\frac{\|\bm R^\mathcal{I}_\mathcal{B}\bm{AM\beta}\|}{m}{\rm d}t\;.
\end{align*}
Our orientation-aware planner concludes with either convergence, collapsing $T_{{\rm max}}$, or a max iteration stop. It is not guaranteed to converge and its success is sensitive to the target orbit and thruster configuration.
\section{Results}
\label{sec:results}
This section presents two examples that illustrate the approaches proposed in this paper. The first example uses a Hohmann transfer with two thruster modes: LVA + ACS, and ACS where the initial $T_{\rm max} = 759.64$ N and $T_{\rm max} = 92.57$ N, respectively. We compare the two modes using Approaches A and B. For Approach B we cold start it or warm start it using Approach A where both start with the respective initial $T_{\rm max}$ for each run's thruster configuration.
The  second example considers the same transfer but with the sensor boresight rotated by $20^\circ$ ($\bm b_1$ towards $-\bm b_3$) to illustrate how the results change depending on the sensor's orientation which we refer to as illustrative example 2.

The results were generated on an MSI Codex R2 desktop with hardware specs of: 14th Gen Intel Core i7-14700F, 20 cores, 28 threads, and 32 GB of RAM. The desktop ran the Windows 11 version 10.0.26200 operating system and the code was implemented on MATLAB R2026a. For each run we utilize the Parallel Computing Toolbox in MATLAB for \texttt{fmincon} where the finite difference gradients are computed in parallel. We show the settings used for both approaches in Table \ref{tab:fmincon opts}. %
\begin{table}[H]
    \caption{Approaches A and B: \texttt{fmincon} settings where $\epsilon_{\rm mach}$ is machine precision.}
    \label{tab:fmincon opts}
    \renewcommand{\tabularxcolumn}[1]{m{#1}}
    \centering
    \small
    \setlength{\tabcolsep}{2pt}
    \setlength{\intextsep}{6pt plus 2pt minus 2pt}
    \renewcommand{\arraystretch}{1.1}
    \begin{tabularx}{\textwidth}{YYY}
        \hline\hline
        \textbf{Setting} & \textbf{Approach A} & \textbf{Approach B} \\ \hline
        Algorithm & SQP & SQP \\
        Objective gradient & analytical, Eq. \eqref{eq: Expanded gradients} & finite difference \\
        Constraint gradient & finite difference & finite difference \\
        Finite difference type & forward & central \\
        Finite difference step size & $\sqrt{\epsilon_{\rm mach}} \approx 1.49 \times 10^{-8}$ & $10^{-4}$ \\
        Optimality tolerance & $10^{-6}$ & $10^{-6}$ \\
        Constraint tolerance & $10^{-8}$ & $10^{-8}$ \\
        Step tolerance & $10^{-10}$ & $10^{-10}$ \\ \hline\hline
    \end{tabularx}
\end{table}
\subsection{Illustrative Example 1: Hohmann Transfer} \label{sec: hohmann}
The Hohmann transfer equations for circular equatorial orbits to obtain the $\Delta v$ term \cite{curtis2019orbital} are:
\begin{align*}
    a &= \frac{r_0+r_{\rm f}}{2}\\
    v_0&= \sqrt{\frac{\mu}{r_0}}\\
    v_{{\rm HT},i} &= \sqrt{\mu\left(\frac{2}{r_i}-\frac{2}{r_0+r_{\rm f}}\right)}, \quad i = 0,{\rm f}\\
    v_{\rm f}&= \sqrt{\frac{\mu}{r_{\rm f}}} \;,
\end{align*}
where $r$ is the radius of a circular orbit, and $a$ is the semi-major axis. With this we can define our $\Delta v$ terms:
\begin{align*}
    \Delta v_0 & = v_{{\rm HT},0}- v_0 \\
    \Delta v_{\rm f} &= v_{\rm f} - v_{{\rm HT},{\rm f}}\\
    \Delta v &= \Delta v_0 + \Delta v_{\rm f}\;.
\end{align*}
We define two orbits with radius of $r_0 = 8000$ km and $r_{\rm f} = 8050$ km and vectors as $\bm r_0 = [8000,0,0]^\top$ km and $\bm r_{\rm f} = [-8050,0,0]^\top$ km. Analytically calculating the Hohmann transfer for the LVA thruster values, we arrive at the first row of Table \ref{tab: thruster-config} which illustrates the fuel burned using the rocket equation \eqref{eq: rocket} and $\Delta v$ for the Hohmann transfer. In Table \ref{tab: thruster-config} we leave some columns as N/A for entries that are not applicable. For the Hohmann transfer, it is analytical so it has negligible wall clock time, no reaction wheel energy used, or \texttt{fmincon} iterations. %
Additionally, the Hohmann transfer has impulsive burns and no pointing constraints. The Hohmann transfer in rows 1 and 13 differs from row 7 due to using the max $I_{\rm sp}$ value for that thruster configuration in their calculation. A similar process is followed for the finite-burn where it has no wasted thrust because it is the baseline for the other approaches, and has no torque values.

Next we apply the finite-burn to our transfer where the optimizer assumes the LVA thruster can point along the optimal thrust vector and the pointing and thruster allocation are ignored. We calculate the $\Delta v$ for the finite-burn using \eqref{eq: rocket}. In Table \ref{tab: thruster-config} row 2 we see a negligible change in the mass and an increase in the $\Delta v$ of $0.014 \%$ (from $21.955$ m/s to $21.958$ m/s), where we define percent increase with the new number compared to the old number as $\% = ((\rm new - old)/old)100\%$. The optimizer took 12 iterations to converge in 5.33 seconds. The burns are no longer impulsive and are both 0.27 min. The finite-burn rows 2, 8, and 14 are presented as the output of the final iteration of the feedback loop of Approach A.

With the $\bm p^*$ from the finite-burn we can now perform our thruster allocation with a strict pointing constraint in accordance with Section \ref{sec: orientation} for both the LVA + ACS and ACS thruster configurations for comparison. Our pointing constraint method guarantees zero pointing error by construction. The thruster allocation uses the burn times provided by the finite-burn portion and thus has the same wall-clock time, burn times, and \texttt{fmincon} iterations. We hold the wall-clock time static for the thruster allocation parts because the calculations are negligible in comparison to the optimizer time, and to focus on how the change from Approach A to Approach B affects the wall-clock time. Additionally, rows 3, 9, and 15 of Table \ref{tab: thruster-config} (one for each example and thruster configuration) are the results of one iteration of Approach A (i.e., the output if there were no feedback loop and there is a large thrust shortfall). They did not converge due to having a large position error and were not included for clarity.
\begin{table}[H]
    \caption{Thruster allocation for two examples and configurations where the rows in red did not converge. The 11th column refers to \texttt{fmincon} iterations.}
    \label{tab: thruster-config}
    \renewcommand{\tabularxcolumn}[1]{m{#1}}
    \centering
    \small
    \setlength{\tabcolsep}{2pt}
    \renewcommand{\arraystretch}{1.1}
    \newcolumntype{Z}[1]{>{\hsize=#1\hsize\linewidth=\hsize\centering\arraybackslash}X}
    \begin{tabularx}{\textwidth}{p{0.2in} p{0.7in} p{0.4in}p{0.4in} p{0.3in} YYYYYp{0.3in}p{1.1in}}
        \hline\hline
         No.&Approach & Fuel Burned $(\rm kg)$ & $\Delta v$ $(\rm m/s)$ & Wasted Thrust (\%)&Max $\tau$ Used $(\rm N\cdot m)$& Burn 1 Time $(\rm min)$& Burn 2 Time $(\rm min)$ & Wall Clock Compute Time $(\rm s)$& Reaction Wheel Energy $(\rm Wh)$&  Iters. & Position Error \newline $(|x|,|y|)$ (m) \\ \hline
         \rowcolor{gray!20} \multicolumn{12}{c}{\emph{Example 1: Thruster Configuration: LVA + ACS}}\\
         1&Hohmann & 7.8126 & 21.955 & N/A & N/A & Impulsive & Impulsive & N/A & N/A & N/A & (0, 0)\\
         2&Finite-burn & 7.8135 & 21.958 & N/A & N/A & 0.27 & 0.27 & 5.33 & N/A & 12 & (0, 0)\\
         3&\textcolor{red}{A: One iter.} & -- &-- & -- & -- & -- & -- & -- & -- & -- & -- \\
         4&A: Converged & 8.2911 & 21.963 & 1.45 & 0.0750 & 0.27 & 0.27 & 5.33 & 8.172 & 12 & (5.0, 11.7) \\
         5&B: Cold start & 8.3535 & 21.958 & 1.93 & 0.0750 & 0.27 & 0.27 & 133.14 & 11.152 & 5 & (0, 0)\\
         6&B: Warm start & 8.0161 & 21.959 & 1.67 & 0.0750 & 0.31 & 0.30 & 570.26 & 8.368 & 44 & (0, 0)\\
         \rowcolor{gray!20}\multicolumn{12}{c}{\emph{Example 1: Thruster Configuration: ACS}}\\
         7&Hohmann & 10.4927 & 21.955 & N/A & N/A & Impulsive & Impulsive & N/A & N/A & N/A & (0, 0)\\
         8&Finite-burn & 10.5746 & 22.128 & N/A & N/A & 2.30 & 2.28 & 7.51 & N/A & 24 & (0, 0)\\
         9&\textcolor{red}{A: One iter.} & -- &-- & -- & -- & -- & -- & -- & -- & -- & --\\
         10&A: Converged & 11.9469 & 22.141 & 10.77 & 0.0750 & 2.30 & 2.28 & 7.51 & 25.721 & 24 & (13.1, 29.8) \\
         11&B: Cold start & 11.9105 & 22.129 & 10.57 & 0.0750 & 2.31 & 2.29 & 1630.28 & 27.464 & 64 & (0, 0)\\
         12&B: Warm start & 11.9105 & 22.129 & 10.57 & 0.0750 & 2.31 & 2.29 & 595.45 & 27.465 & 48 & (0, 0) \\
         \rowcolor{gray!20}\multicolumn{12}{c}{\emph{Example 2: Thruster Configuration: LVA + ACS}}\\
         13&Hohmann  & 7.8126 & 21.955 & N/A & N/A & Impulsive & Impulsive & N/A & N/A & N/A & (0, 0)\\
         14&Finite-burn & 10.5934 & 29.808 & N/A & N/A & 16.71 & 16.47 & 13.48 & N/A & 58 & (0, 0)\\
         15&\textcolor{red}{A: One iter.} & -- &-- & -- & -- & -- & -- & -- & -- & -- & -- \\
         16&A: Converged & 17.1982 & 29.878 & 24.90 & 0.0750 & 16.71 & 16.47 & 13.48 & 78.653 & 58 & (22.9, 44.9) \\
         17&\textcolor{red}{B: Cold start} & -- &-- & -- & -- & -- & -- & -- & -- & -- & -- \\
         18&B: Warm start & 11.5383 & 24.483 & 36.95 & 0.0750 & 5.80 & 6.42 & 783.82 & 49.917 & 152 & (0, 0)
         \\\hline\hline
    \end{tabularx}
\end{table}

\begin{figure}[H]
    \centering
    \begin{subfigure}[b]{\linewidth}
        \centering
        \includegraphics[scale=0.7]{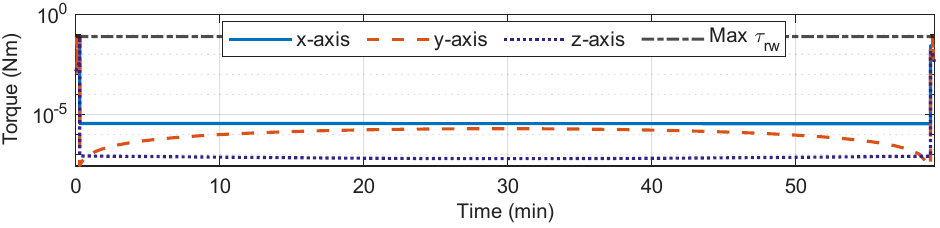}
        \caption{Full transfer.}
        \label{fig:torques full}
    \end{subfigure}

    \vspace{0em}
    \begin{subfigure}[b]{\linewidth}
        \centering
        \includegraphics[scale=0.7]{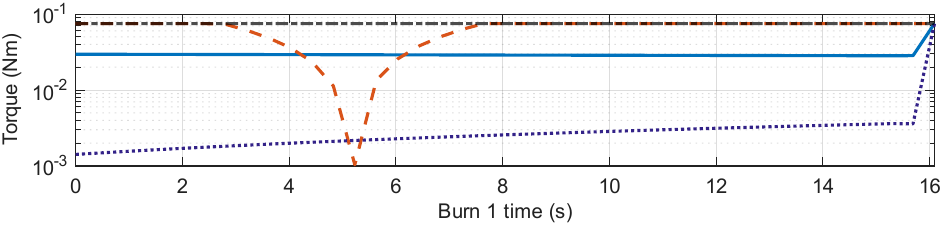}
        \caption{Burn 1.}
        \label{fig:torques burn1}
    \end{subfigure}

    \vspace{0em}
    \begin{subfigure}[b]{\linewidth}
        \centering
        \includegraphics[scale=0.7]{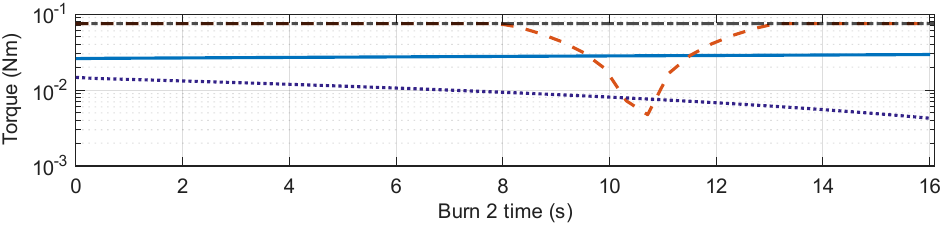}
        \caption{Burn 2.}
        \label{fig:torques burn2}
    \end{subfigure}
    \caption{Ex. 1: Approach A Reaction wheel torques for the LVA + ACS thruster configuration.}
    \label{fig:torques hohmann}
\end{figure}

\begin{figure}[H]
    \centering
    \begin{subfigure}[b]{2.35in}
        \centering
        \includegraphics[scale=0.85]{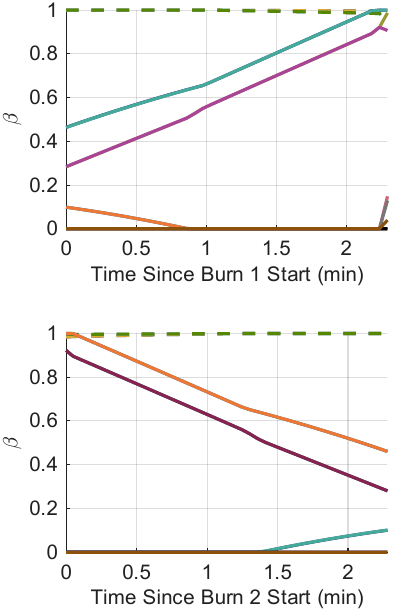}
        \caption{ACS only.}
        \label{fig:beta-acs}
    \end{subfigure}
    \hspace{0.2in}
    \begin{subfigure}[b]{3.15in}
        \centering
        \includegraphics[scale=0.85]{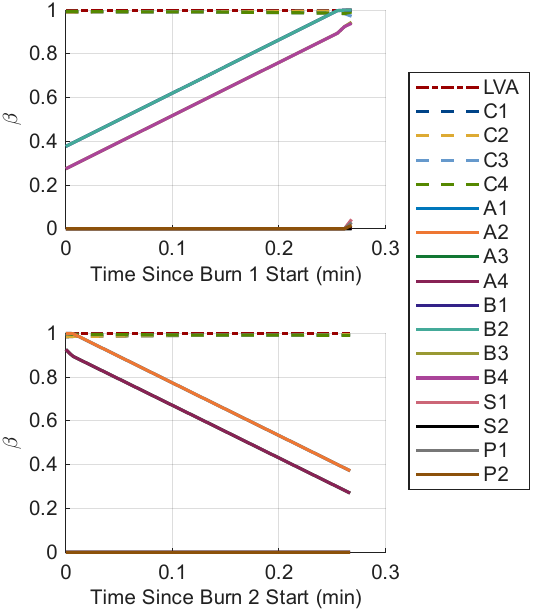}
        \caption{LVA + ACS thruster.}
        \label{fig:beta-hohmann}
    \end{subfigure}
    \caption{$\beta$ throttle allocation comparison.}
    \label{fig:beta-both}
\end{figure}

\begin{figure}[H]
    \centering
    \begin{subfigure}[b]{2.5in}
        \centering
        \includegraphics[scale=0.85]{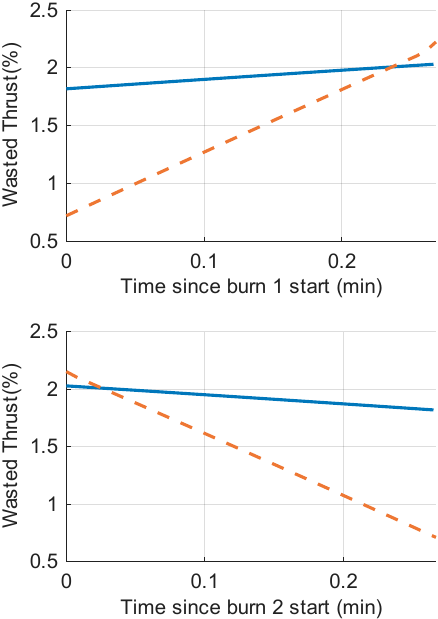}
        \caption{Wasted thrust.}
        \label{fig:wasted-hohmann}
    \end{subfigure}
    \hspace{0.25in}
    \begin{subfigure}[b]{2.5in}
        \centering
        \includegraphics[scale=0.85]{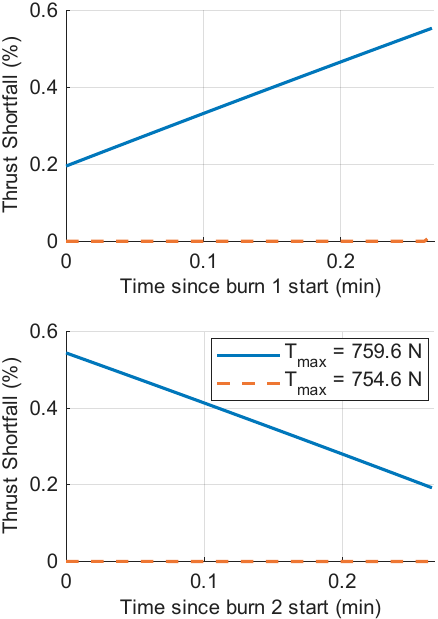}
        \caption{Thrust shortfall.}
        \label{fig:short lva}
    \end{subfigure}
    \caption{LVA + ACS thruster configuration.}
    \label{fig:wasted-short}
\end{figure}

\begin{figure}[H]
    \centering
    \begin{subfigure}[b]{2.7in}
        \centering
        \includegraphics{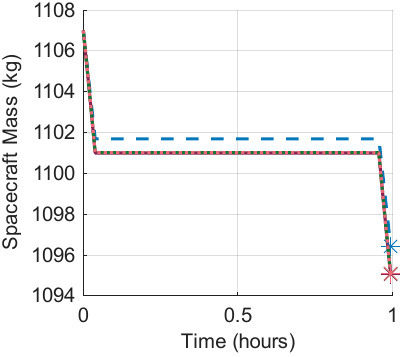}
        \caption{ACS thruster configuration.}
        \label{fig:mass acs}
    \end{subfigure}
    \hspace{0.25in}
    \begin{subfigure}[b]{2.7in}
        \centering
        \includegraphics{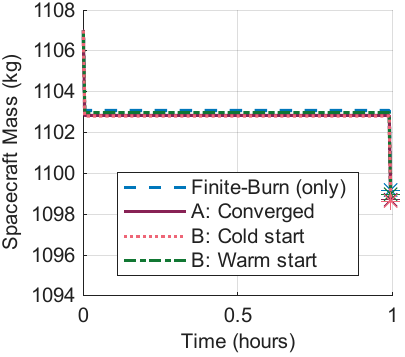}
        \caption{LVA + ACS thruster configuration.}
        \label{fig:mass lva}
    \end{subfigure}
    \caption{Mass used per transfer type.}
    \label{fig:Mass}
\end{figure}

Comparing against the Hohmann transfer our solution for the LVA + ACS thruster configuration in row 4 of Table \ref{tab: thruster-config} we see an increase in the mass used by $6.12 \%$ (from $7.8126$ kg to $8.2911$ kg) and an increase of $\Delta v$ of $0.036 \%$ (from $21.955$ m/s to $21.963$ m/s). Furthermore, we have thrusters canceling each other wasting thrust by $1.45\%$ of the total thrust produced against the commanded thrust. In Fig. \ref{fig:torques hohmann} we show the torques of the reaction wheels for the LVA + ACS thruster configuration where the power is calculated in post-processing using \eqref{eq: power rws ours}. In Fig. \ref{fig:beta-both} we show the $\beta$ values of each thruster for burns 1 and 2. In Fig. \ref{fig:wasted-short} we show the wasted thrust and shortfall thrust for different $T_{{\rm max}}$ values for both burns and for the LVA + ACS thruster configuration. Fig. \ref{fig:Mass} shows the mass used for each approach where the most ideal scenario is the finite-burn solution which burns the least amount of fuel. We see that the cold start for Approach B (row 5 of Table \ref{tab: thruster-config}) uses more propellant than Approach A and when compared against the Hohmann transfer we see an increase of $6.92\%$ (from $7.8126$ kg to $8.3535$ kg) and also see a decrease in fuel for the warm start Approach B (row 6 of Table \ref{tab: thruster-config}) of $4.04\%$ (from $8.3535$ kg to $8.0161$ kg). Comparing the warm start Approach B to the Hohmann transfer we see a mass increase of $2.60\%$ (from $7.8126$ kg to $8.0161$ kg). Of our flyable trajectories we see that warm start Approach B uses the least amount of propellant and trades computation time for zero position error. Looking at Approach A and warm start Approach B we see a decrease in mass of $3.32\%$ (from $8.2911$ kg to $8.0161$ kg). Additionally, the optimizer can ``see'' the thruster allocation allowing it to find a lower-fuel solution.

\begin{figure}[H]
    \centering
    \begin{subfigure}[b]{0.42\linewidth}
        \centering
        \includegraphics[scale=0.85]{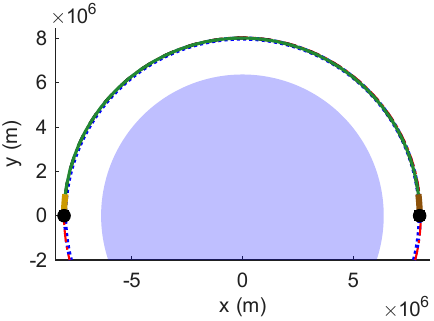}
        \caption{Ex. 1: ACS thruster configuration.}
        \label{fig: ACS Thrust}
    \end{subfigure}%
    \hspace{0.2in}%
    \begin{subfigure}[b]{0.42\linewidth}
        \centering
        \includegraphics[scale=0.85]{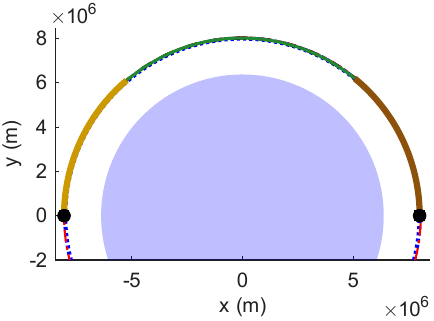}
        \caption{Ex. 2: LVA + ACS thruster configuration.}
        \label{fig:LVA+ACS APP A}
    \end{subfigure}

    \vspace{0.5em}
    \includegraphics[scale=0.85]{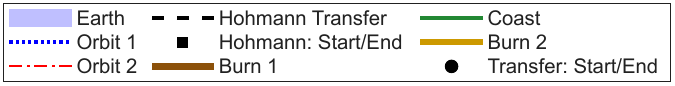} %
    \caption{Sample orbit transfers for examples 1 and 2 using Approach A.}
    \label{fig:orbit-grid}
\end{figure}

For the ACS thruster configuration (rows 7--12 of Table \ref{tab: thruster-config}) similar conclusions can be made, yet we see that cold start Approach B (row 11) and warm start Approach B (row 12) have practically the same values and we see a decrease in computation time of $63.48\%$ (from $1630.28$ s (27.17 min) to $595.45$ s (9.92 min)) where the warm start includes the time values and \texttt{fmincon} iterations of solving Approach A. Additionally, for our worst case (Approach A (row 10)) against the Hohmann transfer (row 7), we see a mass increase of $13.86\%$ (from $10.4927$ kg to $11.9469$ kg) and a $\Delta v$ increase of $0.85\%$ (from $21.955$ m/s to $22.141$ m/s). We waste more thrust than when we have the LVA thruster in the configuration and we use $44.09\%$ (from $8.2911$ kg to $11.9469$ kg) more mass. Also due to the ACS thrusters needing to work harder we see an increase in energy consumption of $214.75\%$ (from $8.172$ Wh to $25.721$ Wh). We show the orbit transfer in Fig. \ref{fig: ACS Thrust} and omit the $\beta$ figures for conciseness where the burn times are not visible for the faster transfers and most plots follow a similar pattern as the ones shown.

Furthermore we can take a look at the position errors of each approach and see that for the converged approaches it is small for the planetary scale of the problem. For large orbit transfers or interplanetary trajectories a position error of 10s to 100s of meters is an acceptable region which shows why the sequential approach has been heavily used in the literature; however hitting the mark exactly becomes increasingly important for RPO, debris avoidance, and orbit transfers in a crowded Earth orbit environment.
\subsection{Comparison of Approaches}
Building on the example presented in Section \ref{sec: hohmann} we use the same Hohmann transfer but compare three approaches: Approach A where the finite-burn is the only step within the optimizer, Approach B where the torque and pointing constraints are within the optimizer, and a warm start Approach B which uses the $\bm p^*$ vector from the output of Approach A. In Approaches A and cold start B, we use the same initial guess as generated using \eqref{eq: p_guess Approach A}. We use the LVA + ACS thruster configuration only in this subsection and present the results of these runs in Table \ref{tab: thruster-config}.  Comparing Approach A (row 4) and the warm start Approach B (row 6) we see a decrease of $\Delta v$ of $0.018\%$ (from $21.963$ m/s to $21.959$ m/s) and an increase in wasted thrust by $15.17\%$ (from $1.45$\% to $1.67$\%). These are traded against compute time where Approach B is $106.99\times$ (from $5.33$ s to $570.26$ s) slower than Approach A but guaranteed to have zero position error from the optimizer. In Table \ref{tab: P vec} we can compare the varying optimal vectors $\bm p^*$  produced from each approach where $p_1,p_5,$ and $p_6$ are the burn, coast, and burn times, respectively and $p_2,p_3,p_4,p_7,p_8,$ and $p_9$ are the commanded thrust components. The guess $\bm p_{\rm guess}$ from \eqref{eq: p_guess Approach A} is the first row. We see that the warm start Approach B (the last row) trades longer burn times and less thrust to achieve the better transfers.

\begin{table}[H]
    \caption{Comparison of approaches (P-Vectors) for Ex. 1 with the LVA + ACS thruster configuration.}
    \label{tab: P vec}
    \renewcommand{\tabularxcolumn}[1]{m{#1}}
    \centering
    \small
    \setlength{\tabcolsep}{2pt}
    \setlength{\intextsep}{6pt plus 2pt minus 2pt}
    \renewcommand{\arraystretch}{1.1}
    \newcolumntype{Z}[1]{>{\hsize=#1\hsize\linewidth=\hsize\centering\arraybackslash}X}
    \begin{tabularx}{\textwidth}{p{0.8in}YYYYYYYYY}
        \hline\hline
         Approach Used & $p_1$ (s)&$p_2$ (N)& $p_3$ (N)&$p_4$ (N)& $p_5$ (s)&$p_6$ (s)&$p_7$ (N)&$p_8$ (N)&$p_9$ (N)\\ \hline
         $\bm p_{\rm guess}$ &16.0101 &0.0  & 759.6361&0.0&   3545.3052 &  15.9286&0.0& -759.6361  &0.0\\
        \textcolor{red}{A: One iter.} & -- & -- & -- & -- & -- &-- & -- & -- &--\\
         A: Converged & 16.0898   & 5.3488      &754.5962&0.0& 3545.1461& 16.0079 &5.2857& -754.5966  &0.0\\
         B: Cold start &16.0440 &5.7436 &758.0754&0.0& 3545.2422 &15.9576 &5.6640&-758.1038&0.0\\
         B: Warm start &  18.4695  & 5.3249  &657.3618 &0.0&3540.7453&18.0290  & 5.3103  & -669.9223 &0.0\\ \hline\hline
    \end{tabularx}
\end{table}
\subsection{Illustrative Example 2: Sensor Boresight Modification }
\begin{figure}[H]
    \centering
    \begin{minipage}[t]{3.2in}
        \centering
        \includegraphics[scale=1]{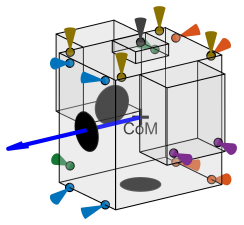}
        \caption{Simplified MESSENGER thruster layout with original boresight pointing direction in blue.}
        \label{fig:ex2_old}
    \end{minipage}
    \hfill
    \begin{minipage}[t]{3.2in}
        \centering
        \includegraphics[scale=1]{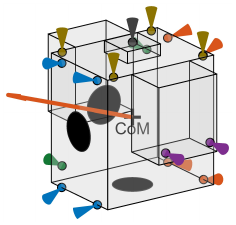}
        \caption{Simplified MESSENGER thruster layout with rotated sensor boresight in orange.}
        \label{fig:ex2_new}
    \end{minipage}
\end{figure}

\begin{figure}[H]
    \centering
    \begin{subfigure}[b]{2.35in}
        \centering
        \includegraphics[scale=0.85]{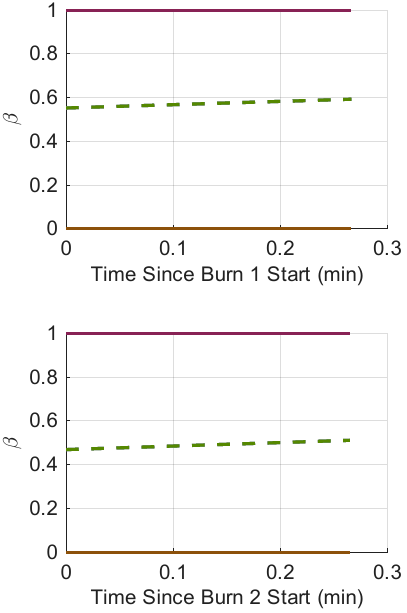}
        \caption{Ex. 2: First iteration $\beta$.}
        \label{fig:beta-1st}
    \end{subfigure}
     \hspace{0.2in}
    \begin{subfigure}[b]{3.15in}
        \centering
        \includegraphics[scale=0.85]{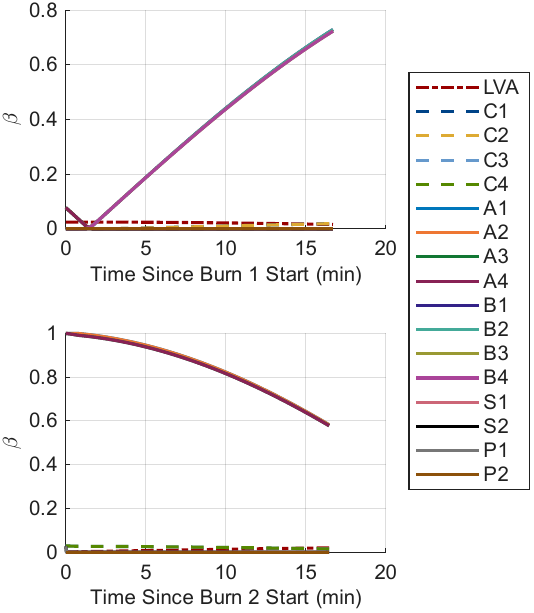}
        \caption{Ex. 2: LVA + ACS thruster.}
        \label{fig:beta-ex2}
    \end{subfigure}
    \caption{$\beta$ throttle allocation comparison.}
    \label{fig:beta-both-ex2}
\end{figure}

\begin{figure}[H]
    \centering
    \includegraphics[width=0.8\textwidth]{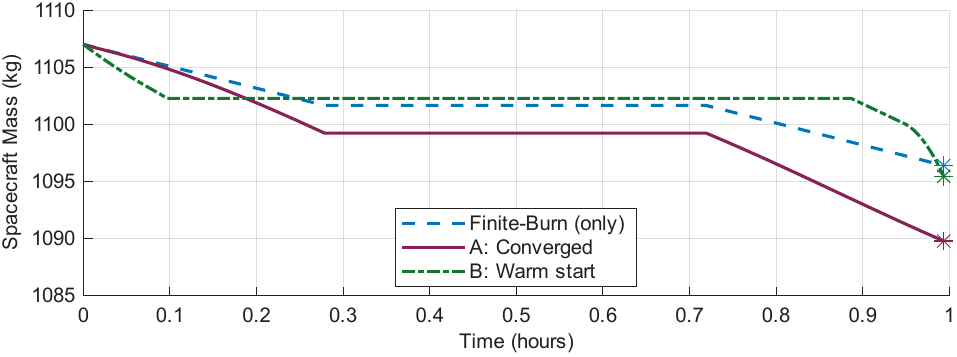}
    \caption{Ex. 2: Mass used for LVA + ACS thruster configuration.}
    \label{fig: ex2 mass}
\end{figure}

\begin{figure}[H]
    \centering
    \begin{subfigure}[b]{2.5in}
        \centering
        \includegraphics[scale=0.85]{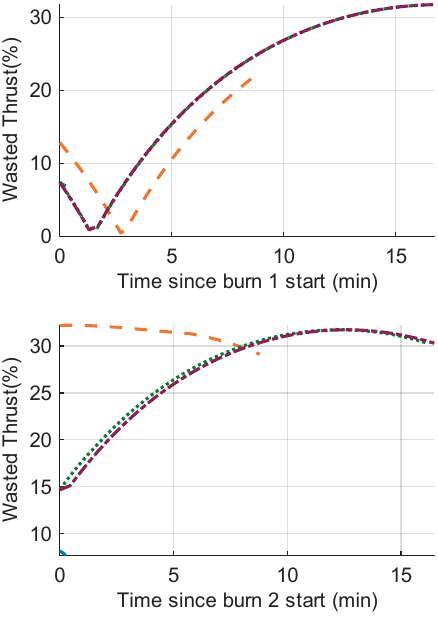}
        \caption{Ex. 2: Wasted thrust.}
        \label{fig:wasted-ex2}
    \end{subfigure}
    \hspace{0.25in}
    \begin{subfigure}[b]{2.5in}
        \centering
        \includegraphics[scale=0.85]{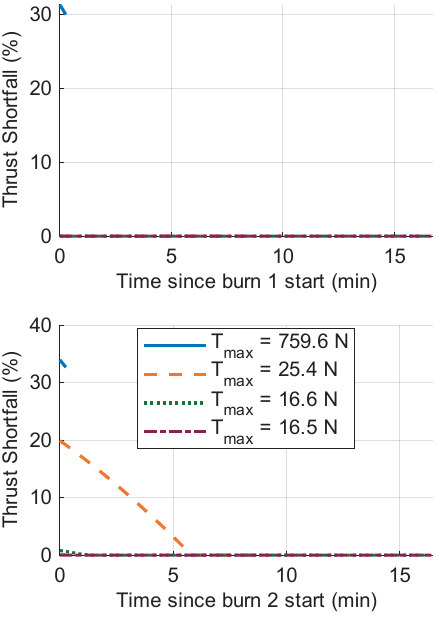}
        \caption{Ex. 2: Thrust shortfall.}
        \label{fig:short-ex2}
    \end{subfigure}
    \caption{LVA + ACS thruster configuration.}
    \label{fig:wasted-short ex 2}
\end{figure}

\begin{figure}[H]
    \centering
    \begin{subfigure}[b]{0.42\linewidth}
        \centering
        \includegraphics[scale=0.85]{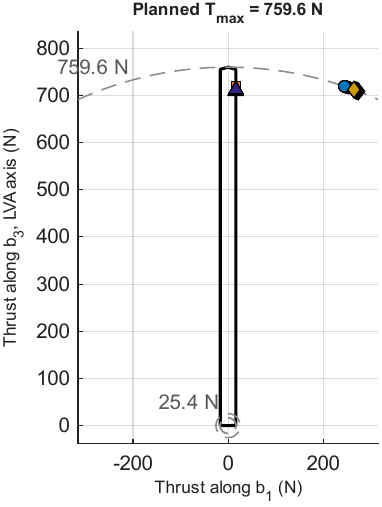}
        \caption{Approach A: first iteration.}
        \label{fig:ex2-poly-first}
    \end{subfigure}%
    \hspace{0.2in}%
    \begin{subfigure}[b]{0.42\linewidth}
        \centering
        \includegraphics[scale=0.85]{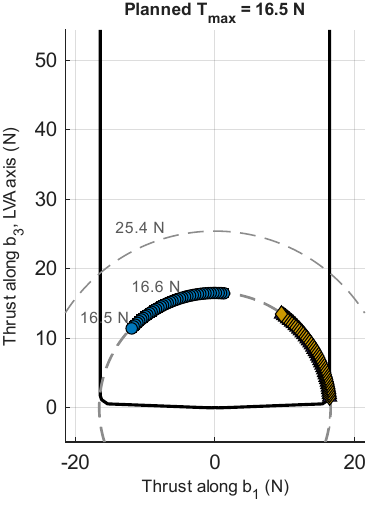}
        \caption{Approach A: converged run.}
        \label{fig:ex2-poly-final}
    \end{subfigure}

    \vspace{0.5em}
    \includegraphics[scale=0.85]{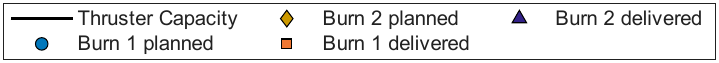}
    \caption{Ex. 2: Burn locations on available thrust on the $\bm b_1$ and $\bm b_3$ axes within the torque limit and for a non-rotating S/C. Dashed lines indicate reduction in thrust magnitudes where the left plot is the first iteration and the right plot is zoomed in on the bottom of the left plot showing which $T_{{\rm max}}$ the outer loop converged on. Both show some sample $T_{\rm max}$ iterations where the maximum thrust decreases with each iteration.}
    \label{fig: Ex 2 T - polytrope}
\end{figure}

In this example, we rotate our sensor boresight vector by $20^\circ$ as shown in Fig. \ref{fig:ex2_new} to $\bm s^\mathcal{B}=[0.9397,0,-0.3420]^\top$, we only consider the LVA + ACS thruster configuration, and only show the figures for Approach A. This alters our thruster allocation on our problem where the LVA thruster is no longer initially aligned with the optimal thrust direction. In Table \ref{tab: thruster-config} we show how the values change for example 2. We see that Approach B with a cold start (row 17) did not converge to a feasible point highlighting why the initial guess based on the max thrust value makes it hard for Approach B to find a solution. Comparing the masses of Approach A (row 16) and the warm start Approach B (row 18) to the Hohmann transfer we see an increase in mass of $120.13\%$ (from $7.8126$ kg to $17.1982$ kg) and $47.69\%$ (from $7.8126$ kg to $11.5383$ kg), respectively. Comparing Approach A to warm start Approach B we see a mass decrease of $32.91\%$ (from $17.1982$ kg to $11.5383$ kg). This demonstrates the benefits of including the thruster and reaction wheel allocation into the optimizer where we see a decrease in propellant used and a corresponding decrease in $\Delta v$, energy consumed and position error. The downside however, is that we see an increase in computation time where Approach B is $58.15\times$ (from $13.48$ s to $783.82$ s (13.06 min)) slower than Approach A. Wasted thrust also increases due to the optimizer requesting a high thrust magnitude for burn 2 where the thrust values for burns 1 and 2 are $\bm p_{2-4}^* = [3.9503,36.3470,0]$ N and $\bm p_{7-9}^* = [665.9431,-365.4680,0]$ N, respectively. We can see that burn 2's commanded thrust magnitude is $759.636$ N which can only be provided along the LVA thruster which is only pointed along one axis and the pointing constraint defines the attitude thus, the allocator attempts to make up the difference and wastes more thrust as a result. In Fig. \ref{fig:LVA+ACS APP A} an example orbit transfer for Approach A is shown in this example where we have the longest burn times. In Fig. \ref{fig:beta-both-ex2} the first iteration's $\beta$ values are shown on the left and the Approach A converged $\beta$ values are shown on the right. In Fig. \ref{fig: ex2 mass} we show the propellant used for each approach showcasing how the propellant used changes with thruster allocation. In Fig. \ref{fig:wasted-short ex 2} we see the wasted and shortfall thrust for each burn. In Fig. \ref{fig: Ex 2 T - polytrope} we can see a comparison of the first $T_{{\rm max}}$ value and the last where the burns move to different portions of the burn profile illustrating how the thrust allocation changes inside the feedback loop.

\subsection{Limitations}
Our approaches are limited to orbit transfers which are within the capabilities of the thruster configuration and that do not produce so much torque that the reaction wheels cannot overcome it. Determining feasible orbit transfers is itself a potential avenue of future research. If one were to ignore torque limits, or change the thruster configuration, large orbit transfers would be possible.

\section{Conclusion}\label{sec:conclusion}
The comparison study of this paper will serve as a foundation for further extensions and research into coupled trajectory design and thruster allocation. We presented a method for sequential refinement orbital transfers with pointing constraints (Approach A), and a method for coupled refinement where the thruster allocation and pointing constraints are given to the optimizer (Approach B). We demonstrated how our method can be used on the canonical Hohmann transfer using the MESSENGER spacecraft with two sensor directions: one where the sensor is aligned with the $\bm b_1$ axis and the second where it is rotated $20^\circ$ off (i.e., examples 1 and 2). We demonstrated that a feedback loop for Approach A allows for a spacecraft to maintain zero pointing error while performing an orbit transfer to within $51$ m of the target orbit. The feedback loop reduces the thrust magnitude along achievable bounds to achieve the orbit transfer. We show Approach A with two thruster configurations, the first has a large velocity adjuster thruster and attitude control thrusters allowing it to use less fuel and the second where the spacecraft only has attitude control thrusters. Both thruster configurations can achieve the Hohmann transfer where the orbit transfer is small. Approach B with a warm start from Approach A was capable of achieving the Hohmann transfer with zero position error at the cost of more compute time and with a $2.60\%$ and $47.69\%$ increase in mass when compared to the Hohmann transfer for examples 1 and 2, respectively. We show a second example where the LVA thruster is not initially aligned with the optimal thrust direction and results in significant fuel savings for warm start Approach B of $32.91\%$ when compared to Approach A. Approach B without the warm start did not converge in example 2 but may with loosened pointing restrictions or a different thruster configuration. Our approaches are limited by finding a well posed orbit transfer where the thruster configuration does not impart high torques on the spacecraft and where the orbit transfer time is fast enough to be done in a single orbit.

Future work may include proving conditions of convergence, loosening the pointing constraints, finding the optimal weights for the cost function, or adding more pointing vectors which the S/C must keep pointed at certain objects. Various aspects of the approach can also be refined, such as allowing the time-of-flight to be varied in the initial step of Approach A and B. Other variations of the problem may involve a moving target point or a sequence of target  points (i.e., waypoints). Alternative solution techniques such as RL techniques may be considered.
\section*{Acknowledgments}
We would like to thank Andrew Rogers Ph.D. of Los Alamos National Laboratory for his detailed involvement in this work and significant advice and guidance.

\textbf{AI usage statement:} AI was used in debugging of code, to assist in finding papers for the literature review, grammar corrections, generation of orbital test cases, assist with derivation steps such as the pointing constraints and conditioning items, and to make bulk plotting edits such as figure width or grayscale adjustments. All work was verified by the authors to be true to the authors' knowledge.
\bibliography{Refs}
\end{document}